\documentclass[onecolumn,10.5pt]{IEEEtran}

\usepackage{geometry}
\usepackage{graphicx}      
\usepackage{subcaption}    
\usepackage{tikz}
\usetikzlibrary{arrows.meta,positioning,calc,fit,shapes.geometric}

\tikzset{ vertex/.style={circle,draw,fill=black,inner sep=0pt, minimum size=3pt}  }

\usepackage{booktabs}      
\usepackage{tabularx}      
\usepackage{array}         
\usepackage{multirow}      
\usepackage{makecell}      
\usepackage{diagbox}       
\usepackage{longtable}     
\usepackage{blkarray}      
\usepackage{adjustbox}     
\usepackage{pifont}
\usepackage{setspace}
\renewcommand{\arraystretch}{1.5}

\newcolumntype{Y}{>{\raggedright\arraybackslash}X}

\usepackage[tbtags]{amsmath}
\usepackage{amssymb}
\usepackage{mathtools}
\usepackage{extarrows}
\usepackage{comment}

\allowdisplaybreaks[4]

\newcommand{\floor}[1]{\left\lfloor #1\right\rfloor}

\usepackage{float}          
\usepackage{algorithm}
\usepackage{algpseudocode}  
\algrenewcommand\algorithmicrequire{\textbf{Input:}}
\algrenewcommand\algorithmicensure{\textbf{Output:}}

\usepackage{enumerate}      
\usepackage{xcolor}         
\usepackage{soul}          
\setulcolor{red}            
\usepackage{comment}        
\usepackage[hidelinks]{hyperref}
\usepackage[thmmarks,amsmath,hyperref]{ntheorem}

\qedsymbol{\ensuremath{\square}}

{
	\theoremstyle{nonumberplain}
	\theoremheaderfont{\bfseries}
	\theorembodyfont{\normalfont}
	\theoremsymbol{\ensuremath{\square}}
	\newtheorem{proof}{Proof}
}

\newtheorem{theorem}{Theorem}[section]
\newtheorem{definition}[theorem]{Definition}
\newtheorem{lemma}[theorem]{Lemma}

\newtheorem{corollary}[theorem]{Corollary}
\newtheorem{proposition}[theorem]{Proposition}

\let\oldendIEEEproof\endIEEEproof
\renewcommand{\endIEEEproof}{
    \oldendIEEEproof
    \addvspace{5pt}
}

\title{On Anti-Collusion Codes with Partial Traceability for Multimedia Fingerprinting\\[0.5cm]}

\author{
{Hongna Yang, Yujie Gu, Yiwei Zhang, Henk D. L. Hollmann, Grigory Kabatiansky\\[0.5cm]
}
\thanks{Hongna Yang is with the School of Data and Computer Science, Shandong Women’s University, Jinan, Shandong, 250300, China, 
and also with 
the State Key Laboratory of Cryptography and Digital Economy Security,
Key Laboratory of Cryptologic Technology and Information Security of Ministry of Education, School of Cyber Science and Technology, Shandong University, Qingdao, Shandong, 266237, China (email: hnyangmath@163.com).

Yujie Gu is with the Faculty of Information Science and Electrical Engineering, Kyushu University, Fukuoka, Japan (e-mail: gu@inf.kyushu-u.ac.jp).

Yiwei Zhang is with the State Key Laboratory of Cryptography and Digital Economy Security, Key Laboratory of Cryptologic Technology and Information Security of Ministry of Education, School of Cyber Science and Technology, Shandong University, Qingdao, China (email: ywzhang@sdu.edu.cn).

Henk D. L. Hollmann is with the Institute of Computer Science, University of Tartu, 51009 Tartu, Estonia (email: henk.d.l.hollmann@ut.ee).

Grigory Kabatiansky is with the Skolkovo Institute of Science and Technology (Skoltech),  121205 Moscow, Russia (email: g.kabatyansky@skoltech.ru).
}

 \thanks{
This research is  supported in part by Shandong Provincial Natural Science Foundation under Grant No. ZR2025QC2244Z,  Shandong Women’s University School Project under Grant No. 2025RCYJ07,  
National Key Research and Development Program of China under Grant No. 2022YFA1004900, National Natural Science Foundation of China under Grant No. 12231014, the Taishan Scholars Program, 
and the Japan Society for the Promotion of Science under Grant No. 24K20736.
 }

}

\begin{document}
	
	\maketitle
	
\begin{abstract}
Multimedia fingerprinting is a  forensic technology for protecting copyrighted content by identifying traitors in collusion attacks.
Existing fingerprinting codes typically focus on either identifying the entire colluding coalition, as with separable codes (SCs), or identifying at least one traitor, as with multimedia codes with the identifiable parent property (MIPPCs).
Notably, there is a gap in traceability between these trace-all and trace-one fingerprinting codes.           
To fill this gap, we introduce $(k,t)$-anti-collusion codes with partial traceability, or $(k,t)$-PACCs, which guarantee the identification of at least	$\min\{k,\ell\}$ traitors from every coalition of size $\ell\le t$.	
We first develop a two-step tracing algorithm with $O(nM^t)$ time complexity.
Next, to investigate the code rates of PACCs, we establish an equivalent characterization of $(k,t)$-PACCs in terms of minimal forbidden $(k,t)$-configurations of bounded size.
Based on it, we derive lower bounds for binary PACCs using constant-weight random coding with expurgation. 
Moreover, we derive upper bounds for binary PACCs via entropy-based arguments. 
The obtained lower and upper bounds for binary PACCs not only provide code rate bounds for all intermediate values $1\le k\le t$, but also improve upon the best-known bounds for binary $\bar t$-SCs (i.e. $k=t$) and binary $t$-MIPPCs (i.e. $k=1$).
Furthermore, we establish lower and upper bounds for $q$-ary PACCs of fixed length $n$ and sufficiently large $q$, which yield the optimal asymptotic code rate of PACCs in certain parameter regimes.

\medskip
		
\begin{IEEEkeywords}
Multimedia fingerprinting, partial traceability, probabilistic method, code rate, traitor tracing, copyright protection 
\end{IEEEkeywords}

\smallskip

\smallskip
\end{abstract}
	
\section{Introduction}
\label{sec:introduction}
Multimedia fingerprinting is a technology to protect copyrighted contents against  unauthorized redistribution by identifying colluding users in collusion attacks~\cite{Barg-Blakley-Kabatiansky-03IT,Chor-F-N-Pinkas,Wu-T-W-Liu}. 
In a fingerprinting system, a unique fingerprint is assigned to each authorized user and embedded into their distributed copy of the content. 
A collusion attack occurs when a set of authorized users, known as traitors or colluders, cooperates to produce a pirated copy and redistribute it illegally. 
Once a pirated copy is found, the distributor aims to identify the traitors.

A code-modulation-based  formulation of this problem is as follows~\cite{Trappe-WuETAL2003}.
Let the host signal be  $\mathbf{x}\in\mathbb{R}^m$, and let $\mathcal{F}=\{\mathbf{f}_i\in\mathbb{R}^m:1\le i\le n\}$ be a set of $n$ orthonormal modulation signals, where $n\le m$.
We assume that these individual modulation signals cannot be directly manipulated by the users. 
User $j$ is assigned a binary vector $\mathbf c_j=(\mathbf c_j(1),\ldots,\mathbf c_j(n))\in\{0,1\}^n$, which specifies the fingerprint
$\mathbf{w}_j = \sum_{i=1}^{n} \mathbf{c}_j(i) \mathbf{f}_i.$
The user then receives the marked copy $\mathbf{y}_j = \mathbf{x} + \mathbf{w}_j$. 
Assuming that the vectors $\mathbf{c}_1,\ldots,\mathbf{c}_M$ are pairwise distinct, 
the $M$ authorized users are naturally represented by a binary code $\mathcal C = \{ \mathbf{c}_j: 1\le j\le M \}\subseteq \{0,1\}^n$, 
where each $\mathbf c_j$ is called a \emph{codeword}.
Suppose that a coalition $J\subseteq [M]$ produces a pirate copy through a \emph{linear collusion attack}~\cite{Trappe-WuETAL2003}, given by
$\widehat{\mathbf{y}}=\sum_{j\in J}\lambda_j\mathbf{y}_j$, where $\lambda_j>0$ for all $j\in J$ and $\sum_{j\in J}\lambda_j=1$. 
The special case $\lambda_j=1/|J|$ for every $j\in J$ is called the \emph{averaging attack}. 
Once the forged copy $\widehat{\mathbf{y}}$ is captured, it is desired to trace all or part of colluders in $J$.

In the traitor tracing phase, assuming that the host signal $\mathbf{x}$ and the modulation signals in $\mathcal{F}$ are known, the orthonormality of $\mathcal{F}$ yields
$r(i)=\langle\widehat{\mathbf{y}}-\mathbf{x},\mathbf{f}_i\rangle=\sum_{j\in J}\lambda_j\mathbf c_j(i)$ for every $i\in[n]$. 
Let $\mathcal{S}(i)=\{\mathbf c_j(i):j\in J\}$.
Since all $\lambda_j>0$ and their sum equals one, the cases $r(i) = 0$, $r(i) = 1$, and $0 <r(i) < 1$ correspond exactly to $\mathcal S(i)=\{0\}$, $\mathcal S(i)=\{1\}$ and $\mathcal S(i)=\{0,1\}$, respectively.
Consequently, the observation determines the coordinate-wise symbol sets $(\mathcal S(1), \cdots, \mathcal S(n))$, and hence the \emph{descendant code} $\operatorname{desc}(\{\mathbf c_j:j\in J\})= \mathcal S(1)\times\cdots\times \mathcal S(n)$.

Under the above binary collusion model with positive weights,
the descendant code provides a combinatorial representation of the tracing evidence.
For $q$-ary codes, we adopt the descendant-code model directly at the combinatorial level (see e.g.~\cite{Cheng-F-J-L-Miao}). 
Given the descendant code of a coalition, the tracing goal is to identify all or part of colluders, corresponding to complete and partial traceability, respectively, see, e.g. \cite{FGHM}.
According to the required traceability, it is desirable to design fingerprinting codes that support a large number of users and admit efficient traitor tracing algorithms.
For a $q$-ary code of length $n$ with $M$ codewords, the \emph{code rate} $R=(\log_q M)/n$ measures the number of users it could accommodate relative to the code length.

In the literature, existing research on multimedia fingerprinting codes highlights two tracing requirements: identifying at least one colluder and identifying the entire coalition.
For example, frameproof codes (FPCs)~\cite{Boneh-Shaw}, separable codes (SCs)~\cite{Cheng-Miao},  and secure codes with list decoding (SCLDs)~\cite{Gu-V-Miao} provide  complete traceability against linear attacks while with different coding mechanisms for identifying all colluders, which  have been investigated extensively, see e.g. \cite{Blackburn-03SIAM-DM,Blackburn-15,Cheng-Ji-Miao12,Dyachkov2019Separable,Gao-Ge-14,Gu-V-Miao,Liu-Ma-Shangguan-25IT,Shangguan-17,Staddon-Stinson-Wei01,Zhao-Zhang24}.
Also, a recent work \cite{Jiang-Wen-Cheng2026} studies complete traceability algorithms particularly for averaging attacks. 
In contrast, another tracing objective is to identify at least one colluder without necessarily identifying the entire coalition, as initially studied through codes with the identifiable parent property (IPPCs)~\cite{Hollmann-L-L-T}. 
For multimedia fingerprinting, Cheng et al.~\cite{Cheng-F-J-L-Miao} developed multimedia codes with the identifiable parent property (MIPPCs), which allow at least one colluder to be identified. Further results on IPP-type tracing models can be found in, e.g.~\cite{Blackburn-IPP-03JCTA,Fernandez-23TIT,Jiang-Gu-Cheng2020,Yang-Gu-Zhang-23ISIT}.
Since requiring the identification of only one colluder is less restrictive than requiring the identification of all colluders, this relaxation on the traceability admits higher code rates as well.

Notably, there is a gap in terms of traceability between these trace-one and trace-all fingerprinting codes. To bridge this gap, we aim to study all the intermediate tracing requirements in this work.
More precisely, suppose that a coalition contains $\ell\le t$ users. Instead of identifying one colluder or all $\ell$ colluders, we require that at least $\min\{k,\ell\}$ colluders be identifiable, where $1\le k\le t$.
To investigate this problem, we introduce \emph{$(k,t)$-anti-collusion codes with partial traceability}, or $(k,t)$-PACCs. 
The particular boundary cases $k=1$ and $k=t$ are $t$-MIPPCs and $\bar{t}$-separable codes, respectively,
while the scenario $1<k<t$ introduces all the intermediate traceability.
The newly introduced $(k,t)$-PACCs can also be applied to user identification in the A-multiple-access channel (A-MAC)~\cite{Chang-Wolf}, a noiseless channel with $M$ users, where at most $t$ users are active at any given time. Let $X=\{x_1,\ldots,x_q\}$ be the input alphabet. At the time moment $i$, the output is a binary vector $\mathbf{y}^{(i)}=(y_1^{(i)},\ldots,y_q^{(i)})$, where $y_j^{(i)}=1$  if and only if at least one active user transmits the symbol $x_j$. Over $n$ time slots, the output sequence $\mathbf{Y}=(\mathbf{y}^{(1)},\ldots,\mathbf{y}^{(n)})$ is precisely  the descendant code of the codewords corresponding to the active users. 
A $t$-signature code for the A-MAC aims to identify all active users when at most $t$ users are simultaneously active (see e.g.~\cite{Egorova-16ISIT}).
Instead of identifying all active users, our $(k,t)$-PACCs require identifying only at least $\min\{k,\ell\}$ of them, where $\ell\le t$ is the number of active users. 
This guarantee offers a practical advantage  for  MAC systems, since identified users can be  allocated communication resources (e.g., via time-division channel access~\cite{Schwartz-04}), 
while the remaining active users can attempt to access the channel again in subsequent access rounds. 
Additionally,
in group testing, related $k$-out-of-$t$ multiple-user-tracing families have been studied with partial traceability, see e.g.~\cite{Alon-Asodi-Trace_many-07,Csuros-Ruszinko,Laczay-Ruszinko}, but their formulation differs from the coding formulation for multimedia fingerprinting considered in this work.

In this work, we study tracing algorithms and code rates for the newly introduced PACCs. As for tracing algorithms,  using the separability property implied by $(k,t)$-PACCs, we give a two-step tracing algorithm with $O(nM^t)$ time complexity.
Moreover, the main focus of this work is to  establish bounds on the largest possible code rates of PACCs.
Our main contributions for code rates of PACCs are summarized as follows.
	
\begin{enumerate}		
\item \emph{Forbidden configurations.}
To derive lower bounds for PACCs, we introduce forbidden $(k,t)$-configurations to characterize PACCs, which unifies the forbidden configurations for both $t$-MIPPCs when $k=1$ and $\bar t$-SCs when $k=t$. 
By establishing bounds on the union size of forbidden $(k,t)$-configurations, we obtain an equivalent characterization of $(k,t)$-PACCs, which forms the basis for deriving lower bounds via random expurgation.

\item \emph{Binary lower bounds.}
We exploit constant-weight random coding with expurgation to eliminate all minimal forbidden configurations to obtain lower bounds for binary PACCs.
To handle the dependencies among coordinates of constant-weight codewords, we introduce an auxiliary random matrix with independent entries to estimate the probability that forbidden configurations occur.
The resulting lower bounds for binary $(k,t)$-PACCs cover all cases $1\le k\le t$.
Furthermore, as shown in Table~\ref{tab:binary-pacc_lower_bounds}, for $3\le t\le 12$, our bounds improve upon the best-known lower bounds for binary $t$-MIPPCs~\cite{Yang-Gu-Zhang-23ISIT} (i.e. $k=1$) and binary $\bar t$-SCs~\cite{Gu-V-Miao} (i.e. $k=t$).

\item \emph{Binary upper bounds.}
We first establish entropy-based properties for binary PACCs and use them to derive four types of coordinate-wise upper bounds. 
Combining these bounds yields a unified upper bound on the asymptotic rate of binary $(k,t)$-PACCs for all $1\le k\le t$.
In particular, the numerical upper bounds shown in Table~\ref{tab:pacc-binary-upper} improve upon the best-known upper bounds of binary $t$-MIPPCs~\cite{Yang-Gu-Zhang-23ISIT} (i.e. $k=1$) and $\bar t$-SCs~\cite{Dyachkov2019Separable,Vorobev2022Separating}  (i.e. $k=t$)  for $4\le t\le 12$.

\item \emph{Large-alphabet bounds and exact rates.}
For sufficiently large $q$ and fixed code length $n$, we derive lower bounds for $q$-ary PACCs via random coding.  
Together with known upper bounds for related codes, we determine the optimal  asymptotic code rates of $q$-ary $(k,t)$-PACCs as $q\to \infty$ in certain parameter regimes, including cases where $k,t,n$ satisfy $3\le k\le t$ and $(k-1)\mid n$.

\end{enumerate}
	
The remainder of this paper is organized as follows.
Section~\ref{Sec:pre:codes} introduces the notation, PACC codes and discusses their relationships with existing fingerprinting codes. Section~\ref{Sec:pre:tracing-alg} presents a tracing algorithm for PACCs, and Section~\ref{Sec:forbid-configu-WPACC} develops the forbidden configurations for PACCs. Sections~\ref{Sec:lower-bound-Binary-PACC} and~\ref{Sec:upper-bounds:binary_PACC} establish lower and upper bounds for binary PACCs, respectively.    
Section~\ref{Sec:bounds:q-ary-PACC} investigates lower and upper bounds for $q$-ary PACCs and the optimal code rate in certain regimes. Finally, Section~\ref{Sec:conclusion} concludes the paper.

\section{Fingerprinting codes}\label{Sec:pre:codes}

Let $n,M,q$ be positive integers, $[n]=\{1,2,\ldots,n\}$ and $Q\triangleq \{0,1,\ldots, q-1\}$ be an alphabet set with size $|Q| = q$.
An \emph{$(n, M, q)$ code $\mathcal{C}$} is a subset of $Q^n$ with $|\mathcal{C}|=M$.
We represent $\mathcal{C}$ as an $n\times M$  matrix whose columns are the codewords. The \emph{rate} of $\mathcal{C}$ is defined as $R(\mathcal{C}) = (\log_q M)/n$. 
For $q=2$, the code is referred to as a binary code, while general $q$ is referred to as the $q$-ary code.
	
For  a nonempty code $\mathcal{C}\subseteq Q^n$, its \emph{descendant code} is defined  as
$\operatorname{desc}(\mathcal{C})= \mathcal{C}(1) \times \cdots \times \mathcal{C}(n)$,
where $\mathcal{C}(i) = \{\mathbf{c}(i) \in Q : \mathbf{c} \in \mathcal{C}\}$
denotes the set of symbols appearing in the $i$th coordinate.
Equivalently, 
\begin{align*}
\operatorname{desc}(\mathcal{C}) 
= \{\mathbf{x} \in Q^n : \mathbf{x}(i) \in \mathcal{C}(i), 1 \leq i \leq n\}.
\end{align*}
For instance, if $\mathcal{C} = \{000, 011, 101\}$, for the subcode $\mathcal C_0=\{000,011\}$, we have $\operatorname{desc}(\mathcal C_0)=\{0\}\times\{0,1\}\times\{0,1\}$.
	
For any descendant code $\mathcal{S} \subseteq Q^n$, if a subcode $\mathcal{C}'\subseteq \mathcal{C}$ satisfies $\operatorname{desc}(\mathcal{C}')=\mathcal{S}$, we say $\mathcal{C}'$ is a \textit{possible parent set} of $\mathcal{S}$ in $\mathcal{C}$. Let
$$\mathcal{P}_t(\mathcal{S}) = \{\mathcal{C}'\subseteq \mathcal{C}:|\mathcal{C}'|\leq t, \operatorname{desc}(\mathcal{C}')=\mathcal{S}\}$$
denote the collection of all the possible parent sets of $\mathcal{S}$ with size at most $t$ in $\mathcal{C}$.

\begin{definition}[\cite{Cheng-F-J-L-Miao,Cheng-Miao,Boneh-Shaw}]
Let $\mathcal{C}$ be an $(n, M, q)$ code.
\begin{enumerate}
\item
$\mathcal{C}$ is called a multimedia code with the identifiable parent property, denoted by $t$-$\mathrm{MIPPC}(n, M, q)$, if for any $\mathcal{C}_0\subseteq \mathcal{C}$ with $|\mathcal{C}_0|\leq t$ and $\mathcal{S}=\operatorname{desc}(\mathcal{C}_0)$, we have
$$\bigcap_{\mathcal{C}'\in \mathcal{P}_t(\mathcal{S})} \mathcal{C}'\neq  \emptyset.$$
\item
$\mathcal{C}$ is  called a $\bar{t}$-separable code, or $\bar{t}$-$\mathrm{SC}(n, M, q)$, if for any distinct $\mathcal{C}_1, \mathcal{C}_2 \subseteq \mathcal{C}$ with $|\mathcal{C}_1| \leq t$ and $|\mathcal{C}_2| \leq t$, we have $\operatorname{desc}(\mathcal{C}_1)\neq \operatorname{desc}(\mathcal{C}_2)$.
\item
$\mathcal C$ is called a $t$-frameproof code, denoted by $t$-$\mathrm{FPC}(n,M,q)$, if for any $\mathcal C'\subseteq\mathcal C$ with $|\mathcal C'|\le t$ and any $\mathbf c\in\mathcal C\setminus\mathcal C'$, there exists $i\in[n]$ such that $\mathbf c(i)\notin\mathcal C'(i)$.
\end{enumerate}
\end{definition}

A $t$-MIPPC guarantees the identification of at least one traitor, whereas a $\bar{t}$-separable code enables the identification of all traitors in any coalition of size at most $t$.
A $t$-frameproof code ensures that no innocent codeword is contained in the descendant of a coalition of size at most $t$ in general; in the binary setting, it also provides complete traceability in multimedia fingerprinting~\cite{Cheng-Miao}.
Notice that there is a gap in traceability between these trace-one and trace-all fingerprinting codes.
To bridge this gap, we introduce a new class of codes, termed $(k,t)$-PACCs, that guarantee the identification of at least $\min\{k,|\mathcal C'|\}$ colluders in any coalition $\mathcal C'$ of size at most $t$, where $1\le k\le t$.

\begin{definition}\label{DEF:PACC-1}
Let $\mathcal{C}$ be an $(n, M, q)$ code. $\mathcal{C}$ is called a $(k,t)$-anti-collusion code with partial traceability, denoted by $(k,t)$-$\mathrm{PACC}(n, M, q)$, where $1\le k\le t$, if for any $\mathcal{C}_0\subseteq \mathcal{C}$ with $|\mathcal{C}_0| \leq t$ and $\mathcal{S}=\operatorname{desc}(\mathcal{C}_0)$, we have		
\begin{align}\label{eq:def_PACC}
    \Big| \bigcap_{\mathcal{C}'\in \mathcal{P}_t(\mathcal{S})} \mathcal{C}' \Big| \ge  \min(k,|\mathcal{C}_0|).
\end{align}
\end{definition}

We remark that a weaker variant of the $(k,t)$-PACC in Definition~\ref{DEF:PACC-1} is the $(k,=t)$-PACC, for which condition~\eqref{eq:def_PACC} is required only for subcodes $\mathcal{C}_0\subseteq\mathcal{C}$ with $|\mathcal{C}_0|=t$.
Note that every $(k,t)$-PACC in Definition~\ref{DEF:PACC-1} is a $(k,=t)$-PACC, but the converse does not hold in general.
In this paper, we focus on $(k,t)$-PACCs as defined in Definition~\ref{DEF:PACC-1}.

We next establish relationships among PACCs, MIPPCs and SCs. 

\begin{proposition}\label{propo-PACC-relation}
Let $\mathcal{C}$ be an $(n, M, q)$ code and let $1\le k\le t$ and $t\ge 2$.
\begin{enumerate}[(i)] 
\item 
If $\mathcal{C}$ is a $(k,t)$-PACC, then $\mathcal{C}$ is a $(k',t')$-PACC for  $1\le k'\le k$ and $k'\le t'\le t$.

\item  If $k\ge 2$ and $\mathcal{C}$ is a $(k,t)$-PACC, then $\mathcal{C}$ is a $\bar{k}$-SC. 
			
\item 
$\mathcal{C}$ is a $(1,t)$-PACC if and only if it is a $t$-MIPPC. 

\item $\mathcal{C}$ is a $(t,t)$-PACC if and only if it is a $\bar{t}$-SC.
\end{enumerate}
\end{proposition}
\begin{proof}
For (\romannumeral1), let $\mathcal{C}$ be a $(k,t)$-PACC, and let $k'$ and $t'$ satisfy $1\le k'\le k$ and $k'\le t'\le t$.
For any nonempty subcode $\mathcal{C}_0\subseteq\mathcal{C}$ with $|\mathcal{C}_0|\le t'$, let $\mathcal S=\operatorname{desc}(\mathcal{C}_0)$.
Since $\mathcal{P}_{t'}(\mathcal S)\subseteq\mathcal{P}_t(\mathcal S)$,
by Definition~\ref{DEF:PACC-1} we have
$\big|\bigcap_{\mathcal{C}'\in\mathcal{P}_{t'}(S)}\mathcal{C}'\big|
\ge \big|\bigcap_{\mathcal{C}'\in\mathcal{P}_t(S)} \mathcal{C}'\big|
\ge \min\{k,|\mathcal{C}_0|\} \ge \min\{k',|\mathcal{C}_0|\}.$
Hence, $\mathcal{C}$ is a $(k',t')$-PACC. Thus, (\romannumeral1) holds.

For (ii), let $\mathcal{C}$ be a $(k,t)$-PACC. We will prove that $\mathcal{C}$ is a $\bar{k}$-SC. 
To get a contradiction, suppose there exist two distinct $\mathcal{C}_1, \mathcal{C}_2\subseteq \mathcal{C}$ with $|\mathcal{C}_1|, |\mathcal{C}_2|\leq k$ such that $\operatorname{desc}(\mathcal{C}_1) =\operatorname{desc}(\mathcal{C}_2)$.
First, consider $|\mathcal{C}_1|\neq |\mathcal{C}_2|$ and assume that $|\mathcal{C}_1|< |\mathcal{C}_2|$.
For $\mathcal{S}'=\operatorname{desc}(\mathcal{C}_2)$,  we have $\mathcal{C}_1\in \mathcal{P}_t(\mathcal{S}')$ by the supposition.
According to Definition \ref{DEF:PACC-1}, $$\big| \bigcap_{\mathcal{C}'\in \mathcal{P}_t(\mathcal{S}')} \mathcal{C}' \big| \ge  \min(k,|\mathcal{C}_2|)>|\mathcal{C}_1|,$$ 
contradicting that $\mathcal{C}_1\in \mathcal{P}_t(\mathcal{S}')$.
On the other hand, if $ |\mathcal{C}_1|= |\mathcal{C}_2|$, then for $\mathcal{S}'=\operatorname{desc}(\mathcal{C}_2)$, by Definition \ref{DEF:PACC-1}, we obtain
\begin{align*}
\big| \bigcap_{\mathcal{C}'\in \mathcal{P}_t(\mathcal{S}')} \mathcal{C}' \big| \ge  \min(k,|\mathcal{C}_2|)=|\mathcal{C}_2|.
\end{align*} 
And since $\operatorname{desc}(\mathcal{C}_1) =\operatorname{desc}(\mathcal{C}_2)$, $\mathcal{C}_1\in \mathcal{P}_t(\mathcal{S}')$ implies $\mathcal{C}_1= \mathcal{C}_2$, contradicting that  $\mathcal{C}_1$ and $ \mathcal{C}_2$ are distinct.  
Therefore, we have $\operatorname{desc}(\mathcal{C}_1) \neq \operatorname{desc}(\mathcal{C}_2)$, and thus $\mathcal{C}$ is a $\bar{k}$-SC. Then (\romannumeral2) follows.

The equivalence between a $(1,t)$-PACC and a $t$-MIPPC follows directly from the definitions, so (\romannumeral3) follows.

Finally, we proceed to prove (\romannumeral4). 
Apply (\romannumeral2) with $k=t$, every $(t,t)$-PACC is a $\bar{t}$-SC.
For the other direction, let $\mathcal{C}$ be a $\bar{t}$-SC, we will show $\mathcal{C}$ is a $(t,t)$-PACC.
Let $\mathcal{C}_0 \subseteq \mathcal{C}$, $|\mathcal{C}_0|\le t$ and $\mathcal{S}=\operatorname{desc}(\mathcal{C}_0)$, consider  $\mathcal{P}_{t}(\mathcal{S})$.
Suppose that there exists $\mathcal{C}'\subseteq \mathcal{C}$ with $\mathcal{C}' \neq \mathcal{C}_0$ and $|\mathcal{C}'|\le t$, such that $\operatorname{desc}(\mathcal{C}')=\mathcal{S}$. Then  $\operatorname{desc}(\mathcal{C}_0)=\operatorname{desc}(\mathcal{C}')$, which contradicts the $\bar t$-separability of $\mathcal C$.
Thus, the supposition does not hold and $\mathcal{P}_{t}(\mathcal{S}) = \{\mathcal{C}_0\}$,  implying that $\mathcal{C}$ is a $(t,t)$-PACC. (\romannumeral4) follows.~
\end{proof}	
		
Let $M_{\rm PACC}(k,t,n, q)$,   $M_{\rm MIPPC}(t,n,q)$, $M_{\rm SC}(\bar{t},n,q)$, and $M_{\rm FPC}(t,n,q)$ denote the maximum sizes of a $q$-ary $(k,t)$-PACC, $t$-MIPPC, $\bar{t}$-SC, and $t$-FPC of length $n$ over an alphabet of size $q$, respectively, where $k\le t$.
	
\begin{itemize}
\item For $q=2$, i.e. binary codes, and  
$\mathcal C\in\{\mathrm{PACC},\mathrm{MIPPC},\mathrm{SC}, \mathrm{FPC}\}$,
we define its \emph{largest asymptotic code rate} by
$$R_{\mathcal C}(\theta)=\limsup_{n\rightarrow \infty} \frac{\log_2 M_{\mathcal C }(\theta,n, 2)}{n},$$
where $\theta$ stands for $(k,t)$, $t$,  $\bar t$, or $t$ according as $\mathcal C$ is $\mathrm{PACC}$,  $\mathrm{MIPPC}$, $\mathrm{SC}$,  or $\mathrm{FPC}$, respectively.
		
\item For $q$-ary codes of length $n$, and 
$\mathcal C\in\{\mathrm{PACC},\mathrm{MIPPC},\mathrm{SC},\mathrm{FPC}\}$, we define its \emph{largest asymptotic code rate} by
$$R_{\mathcal C}(\theta,n)=\limsup_{q\rightarrow \infty} \frac{\log_q M_{ \mathcal C}(\theta,n,q)}{n},$$
where $\theta$ has the same meaning as above.
\end{itemize}

The following rate relations follow immediately from Proposition~\ref{propo-PACC-relation} and the fact that every $\bar{k}$-SC is a $(k-1)$-FPC for $k\ge 2$~\cite{Cheng-Miao}.
\begin{corollary} \label{equa:R-WMIPPC_t-MIPPC_t-SC_t}
Let $ 1\le k\le t$ and $t\ge 2$, and let $k'$ and $t'$ be integers satisfying $1\le k'\le k$ and $k'\le t'\le t$.  The following rate relations hold.
\begin{itemize}
\item	
For binary codes, 
   \begin{enumerate}
  \item $R_{\rm PACC}(k,t)\le R_{\rm PACC}(k',t')$;
  \item $R_{\rm PACC}(k,t) \le R_{\rm SC}(\bar{k})\le R_{\rm FPC}(k-1)$ for $k\ge 2$;      
  \item $R_{\rm PACC}(1,t)=R_{\rm MIPPC}(t)$, and $R_{\rm PACC}(t,t)=R_{\rm SC}(\bar{t})$.
  \end{enumerate}
\item		
  For $q$-ary codes of length $n$,  
  \begin{enumerate}
  \item $R_{\rm PACC}(k,t,n)\le R_{\rm PACC}(k',t',n)$; 
  \item  $R_{\rm PACC}(k,t,n)\le R_{\rm SC}(\bar{k},n)\le R_{\rm FPC}(k-1,n)$ for $k\ge 2$;

  \item $R_{\rm PACC}(1,t,n)=R_{\rm MIPPC}(t,n)$, and $R_{\rm PACC}(t,t,n)=R_{\rm SC}(\bar{t},n)$.  
  \end{enumerate}
\end{itemize}         
\end{corollary}

\section{Tracing algorithm}\label{Sec:pre:tracing-alg}
In this section, we provide a tracing algorithm for $(k,t)$-PACCs. 
For a coalition of size $\ell$, $1\le \ell\le t$, it identifies all traitors when  the coalition size $\ell\le k$, and at least $k$ traitors when  the coalition size $\ell\ge k$. 
	
We first show that $(k,t)$-PACCs imply the following separability property, which will  be used to identify coalitions of size less than $k$ in Algorithm \ref{alg:pacc-tracing}.
\begin{proposition}\label{prop:k-sc-separability}
Let $2\le k\le t$. If $\mathcal{C}$ is a  $(k,t)$-$\mathrm{PACC}$, then for any distinct $\mathcal{C}_1, \mathcal{C}_2\subseteq \mathcal{C}$ satisfying $|\mathcal{C}_1|\leq k-1$ and $|\mathcal{C}_2|\leq t$, we have 
$\operatorname{desc}(\mathcal{C}_1) \neq \operatorname{desc}(\mathcal{C}_2).$
\end{proposition}
\begin{proof}
If $|\mathcal{C}_2|\le k$, then $\operatorname{desc}(\mathcal{C}_1) \neq \operatorname{desc}(\mathcal{C}_2)$ follows directly from Proposition~\ref{propo-PACC-relation}(ii), since $\mathcal{C}$ is a  $\bar k$-SC.
Now suppose $|\mathcal{C}_2|> k$ and, to the contrary, that $\operatorname{desc}(\mathcal{C}_1) =\operatorname{desc}(\mathcal{C}_2).$
Let $\mathcal{S}=\operatorname{desc}(\mathcal{C}_2)$.  Since $\mathcal{C}_1\in \mathcal{P}_t(\mathcal{S})$, we have $\big| \bigcap_{\mathcal{C}'\in \mathcal{P}_t(\mathcal{S})} \mathcal{C}' \big| \le  |\mathcal{C}_1|<k$. However, since $\mathcal{C}$ is a $(k,t)$-PACC, it should hold that  
$\big| \bigcap_{\mathcal{C}'\in \mathcal{P}_t(\mathcal{S})} \mathcal{C}' \big| \ge  \min(k,|\mathcal{C}_2|)=k$,  
which is a contradiction.
Therefore, $\operatorname{desc}(\mathcal{C}_1) \neq \operatorname{desc}(\mathcal{C}_2).$~
\end{proof}

Proposition~\ref{prop:k-sc-separability} shows that, in a $(k,t)$-PACC, a coalition of size less than $k$ cannot share the same descendant with any coalition of size at most $t$. This property will be used to establish the tracing algorithm as in Algorithm~\ref{alg:pacc-tracing}.
For a code $\mathcal{C}=\{\mathbf{c}_1,\ldots,\mathbf{c}_M\}$ and an index set $I\subseteq[M]$, let $\mathcal{C}_I\triangleq\{\mathbf{c}_i:i\in I\}\subseteq \mathcal{C}$.

\begin{algorithm}[h]
\caption{Tracing algorithm for $(k,t)$-{\rm PACC}}
\label{alg:pacc-tracing}
\begin{algorithmic}[1]
\Require{a $(k,t)$-PACC code $\mathcal{C}=\{\mathbf{c}_1,\ldots,\mathbf{c}_M\}$; an observed descendant code $\mathcal{S}$}
	\Ensure{a set $\mathcal{T}$ of  identified traitors}
			
	\State $\mathcal P \gets \emptyset$ \Comment{Initialize the candidate family}
			
	\For{each index set $I\subseteq [M]$ with $1\le |I|\le k-1$ } \Comment{Stage 1}
	\If{$\operatorname{desc}(\mathcal{C}_I)=\mathcal{S}$}
	\State $\mathcal{T}\gets \mathcal{C}_I$
	\State  \Return $\mathcal{T}$
	\EndIf
	\EndFor
			
	\For{each index set $I\subseteq [M]$ with $k\le |I|\le t$} \Comment{Stage 2}
	\If{$\operatorname{desc}(\mathcal{C}_I)=\mathcal{S}$}
	\State $\mathcal{P}\gets \mathcal{P}\cup\{\mathcal{C}_I\}$
	\EndIf
	\EndFor
			
	\State $\mathcal{T}\gets \displaystyle\bigcap_{\mathcal{C}'\in\mathcal{P}} \mathcal{C}'$ 
	\State \Return $\mathcal{T}$		
\end{algorithmic}
\end{algorithm}

\begin{theorem}\label{thm:alg-trace-comlex}
Let  $t\ge 2$ and $1\le k\le t$. Then a $(k,t)$-$\mathrm{PACC}(n,M,q)$ admits a tracing algorithm with $O(nM^t)$ time complexity.
\end{theorem}
\begin{proof}
Let $\mathcal{S}=\operatorname{desc}(\mathcal{C}_0)$ for some $\mathcal C_0\subseteq \mathcal C$ with $1\le |\mathcal{C}_0|\le t$. 
First, suppose that  $k\ge2$ and $|\mathcal{C}_0|\le k-1$. When Algorithm \ref{alg:pacc-tracing} reaches the index set $I_0\subseteq [M]$ such that $\mathcal C_{I_0}=\mathcal C_0$, it has $\operatorname{desc}(\mathcal{C}_{0})=\mathcal{S}$.
Moreover, if an index set $I\subseteq[M]$ with $|I|\le k-1$ satisfies $\operatorname{desc}(\mathcal{C}_{I})=\mathcal{S}$, then Proposition \ref{prop:k-sc-separability} implies $\mathcal{C}_{I}=\mathcal{C}_{0}$. Thus the algorithm returns exactly $\mathcal C_0$.

It remains to consider the case $k\le |\mathcal C_0|\le t$, where $1\le k\le t$.
In this case, according to Proposition~\ref{prop:k-sc-separability}, the first stage cannot return any index set of size less than $k$ whose corresponding subset of $\mathcal C$ has the same descendant as $\mathcal C_0$.
Thus, Algorithm~\ref{alg:pacc-tracing} proceeds to the second stage,  where it constructs
$$\mathcal P_t(\mathcal{S})=\mathcal P=\left\{  \mathcal{C}'\subseteq \mathcal{C}: k\le |\mathcal C'|\le t, \operatorname{desc}(\mathcal C')=\mathcal{S} \right\}.$$     
By the definition of $(k,t)$-$\mathrm{PACC}$, we have  $\big|\bigcap_{\mathcal{C}'\in \mathcal{P} } \mathcal{C}' \big|=\big|\bigcap_{\mathcal{C}'\in \mathcal{P}_t(\mathcal{S})} \mathcal{C}' \big|\ge k$.     
Since $\mathcal C_0\in\mathcal P$, we also have
 $\bigcap_{\mathcal C'\in\mathcal P}\mathcal C'\subseteq \mathcal C_0$. 
In other words, Algorithm \ref{alg:pacc-tracing} can identify at least $k$ real traitors.
				
For specific $k$ and $t$, the first stage requires $O(nM^{k-1})$ time and the second stage requires $O(nM^t)$ time. Thus, the total running time is $O(nM^{k-1})+O(nM^t)=O(nM^t)$, which completes the proof.
\end{proof}
	
\section{Forbidden $(k,t)$-configurations}
\label{Sec:forbid-configu-WPACC}
In this section, we introduce forbidden $(k,t)$-configurations to characterize obstructions to partial traceability, which generalize the forbidden $t$-configurations (corresponding to $k=1$) used in \cite{Barg-Cohen-E-K-Zemor,Gu-C-K-Miao, Staddon-Stinson-Wei01} to study parent-identifying codes. Moreover, we establish a new relationship between forbidden $(k,t)$-configurations and PACCs, which will be used to derive new lower bounds for binary and $q$-ary PACCs in Sections \ref{Sec:lower-bound-Binary-PACC} and \ref{Sec:bounds:q-ary-PACC} afterwards. 

\subsection{Minimal  forbidden $(k,t)$-configurations}
We first provide the definition of forbidden $(k,t)$-configurations as below.
\begin{definition}\label{def:forbidden-k-configu}
Let $\mathcal{C}$ be a code. Then $\mathcal{R}=\{\mathcal{R}_1, \ldots,\mathcal{R}_m\}$ is called  a  forbidden $(k,t)$-configuration in $\mathcal{C}$ if
\begin{itemize}
\setlength{\itemsep}{2pt}
	\item[(a)] $\mathcal{R}_j \subseteq \mathcal{C}$,  $ 1 \le |\mathcal{R}_j|\leq t$ for each $1\leq j\leq m$; 
	\item[(b)] $\operatorname{desc}(\mathcal{R}_1)=\cdots =\operatorname{desc}(\mathcal{R}_m),$ that is, for each $i\in[n]$,	$\mathcal{R}_1(i)=\cdots =\mathcal{R}_m(i)$;
	\item[(c)] $|\bigcap_{j=1}^m \mathcal{R}_j | \le \min\{k,r_{\max}\}-1$, where $r_{\max}:=\max \limits_{1\le j \le m}|\mathcal{R}_j|$.
\end{itemize}
The union size of $\mathcal{R}$ is $|\bigcup_{j=1}^m\mathcal{R}_j|$.
Moreover, a  forbidden $(k,t)$-configuration $\mathcal{R}=\{\mathcal{R}_1, \ldots,\mathcal{R}_m\}$ is called \textbf{minimal} if for any $j\in[m]$, it holds that 
$$\Big| \bigcap_{\substack{1\le \ell\le m, \\  \ell\neq j}}\mathcal{R}_\ell \Big| \geq \min\Big\{	k,\max_{\substack{1\le \ell\le m, \\  \ell\neq j}}|\mathcal{R}_\ell| \Big\}. $$
\end{definition}

Now we analyze forbidden $(k,t)$-configurations with at least three members, that is, $\mathcal{R}=\{\mathcal{R}_1, \ldots,\mathcal{R}_m\}$ with $m\ge 3$.

\begin{lemma}\label{lem:m>2-configu}
Let $1\le k \le t$ and $m\ge 3$. If  $\mathcal{R}=\{\mathcal{R}_1, \ldots,\mathcal{R}_m\}$ is a minimal forbidden $(k,t)$-configuration, then the following properties hold: 
\begin{itemize}\setlength{\itemsep}{2pt}
    \item[1)] $k\leq |\mathcal R_j|\leq t$ for any $j\in[m]$; 
    \item[2)] $m\le t-k+2$; 
    \item[3)] $k+m-1\le \Big|\bigcup_{j=1}^m\mathcal{R}_j \Big| \le f_{k,t}(m)$, where $f_{k,t}(m):= -m^2+(t-k+3)m+k-1.$
\end{itemize}
\end{lemma}
\begin{proof}

\textbf{1)}
For $j\in[m]$, let $r_{\max}^{(j)}:=\max\limits_{\substack{1\le \ell\le m, \\  \ell\neq j}}|\mathcal{R}_\ell|$. 
Since $m\ge 3$, at least two distinct members remain after removing $\mathcal{R}_j$. Thus, $\Big| \bigcap\limits_{\substack{1\le \ell\le m, \\  \ell\neq j}}\mathcal{R}_\ell \Big| < r_{\max}^{(j)}$.
By minimality,
$$\min\big\{k, r_{\max}^{(j)} \big\}\le \Big| \bigcap_{\substack{1\le \ell\le m, \\  \ell\neq j}}\mathcal{R}_\ell \Big| < r_{\max}^{(j)}.$$
It follows that  $\Big| \bigcap\limits_{\substack{1\le \ell\le m, \\  \ell\neq j}}\mathcal{R}_\ell \Big|\ge k$ for each $j\in[m]$.
Consequently, $|\mathcal{R}_\ell|\ge \Big| \bigcap\limits_{\substack{1\le \ell\le m, \\  \ell\neq j}}\mathcal{R}_\ell \Big|\ge k$ for $\ell\ne j$. Choosing $j'\in[m]\setminus \{j\}$ and  applying the preceding argument with $j'$ in place of $j$, we have $|\mathcal{R}_j|\ge \Big| \bigcap_{\substack{\ell\neq j'}}\mathcal{R}_\ell \Big|\ge k$.
Together with $|\mathcal R_j|\le t$ from Definition~\ref{def:forbidden-k-configu}(a), this proves 1). 

\vspace{2pt}
\textbf{2)}
Let $\mathcal U=\bigcup_{j=1}^{m}\mathcal{R}_j,	 \mathcal I=\bigcap_{j=1}^{m}\mathcal{R}_j$,  and $a= |\mathcal I|.$
Since $\mathcal{R}$ is forbidden, $a\leq k-1.$	 
For each $j\in[m]$, define $$ \Delta_j=\Big(\bigcap_{1\le \ell\le m, \atop \ell\ne j}\mathcal R_\ell\Big)\setminus \mathcal I.$$

By the minimality of $\mathcal R$, together with $|\mathcal{R}_j|\ge k$ for each $j\in[m]$ by 1), we have
	$$a + | \Delta_j|= \Big|\bigcap_{1\le \ell\le m, \atop \ell\ne j}\mathcal R_\ell\Big|\ge \min\Big\{k, \max_{\substack{1\le \ell\le m, \\  \ell\neq j}}|\mathcal{R}_\ell|\Big\} = k, $$ 
thus $| \Delta_j|\ge k-a.$
Moreover, 
\begin{enumerate}\setlength{\itemsep}{2pt}
\item[i)] $\Delta_j\cap \mathcal I=\emptyset$ and $\Delta_j\cap \mathcal R_j=\emptyset$, for any $j\in[m]$;
\item[ii)] $\Delta_j\subseteq \mathcal R_\ell$ for any $\ell\ne j$; 
\item[iii)] The sets $\Delta_1,\ldots,\Delta_m$ are pairwise disjoint.
\end{enumerate}
In fact, i) and ii) hold by the definition of $\Delta_j$.
Suppose iii) does not hold, and there exists an element $\mathbf c \in \Delta_i\cap \Delta_j$ for $i\neq j$. Then  
$\mathbf c\in\mathcal R_\ell$ for every $\ell\ne i$ by the definition of $\Delta_i$, and $\mathbf c\in\mathcal R_i$ by the definition of $\Delta_j$. Thus $\mathbf c\in\mathcal I$, contradicting $\Delta_i\cap\mathcal I=\emptyset$ as in i).

\vspace{2pt}
Consequently, for each $j$,
$\mathcal R_j\supseteq \mathcal I\cup \big(\bigcup\limits_{1\le \ell\le m, \atop \ell\ne j}\Delta_\ell \big)$, and then
$$t\ge |\mathcal R_j|\ge a+\sum_{1\le \ell\le m, \atop  \ell\ne j}|\Delta_\ell|\ge a+(m-1)(k-a).$$
Since $k-a\ge1$, this gives $$m\le \frac{t-a}{k-a}+1	=\frac{t-k}{k-a}+2\le t-k+2,$$ 
and 2) follows.

\vspace{2pt}
\textbf{3)}
Since the $\Delta_j$'s are pairwise disjoint and
	$\mathcal I\cup \big( \bigcup_{j=1}^m\Delta_j \big) \subseteq\mathcal U$,
$$|\mathcal U|\ge a+\sum_{j=1}^m|\Delta_j| \ge a+m(k-a) =k+(m-1)(k- a) \ge k+m-1.$$

For the upper bound, count incidences between the elements of $\mathcal U$ and the members of $\mathcal R_1,\ldots,\mathcal R_m$. 
Every element of $\mathcal I$ belongs to all $m$ members of $\mathcal R$, every element of $\bigcup_{j=1}^m \Delta_j$ belongs to exactly $m-1$ members, and every remaining element of $\mathcal U$ belongs to at least one member. Thus
$$mt\ge \sum_{j=1}^m|\mathcal R_j|\ge  |\mathcal U| +(m-1)a + (m-2)\sum_{j=1}^m|\Delta_j|.$$  
By $\sum_{j=1}^m|\Delta_j|\ge m(k-a)$, we obtain
	\begin{align*}
	|\mathcal U| &\le mt-(m-1)a-(m-2)\sum_{j=1}^m|\Delta_j| \\
	& \le mt-m(m-2)k+(m^2-3m+1)a\\
	& \le -m^2+(t-k+3)m+k-1\\
	& =f_{k,t}(m),
	\end{align*}
where the last inequality follows by $a\le k-1$ as in 2) and the fact that $m^2-3m+1>0$ for $m\ge 3$.
Then 3) follows.
\end{proof}

Accordingly, we have the following upper bound for minimal forbidden $(k,t)$-configurations.
\begin{lemma}\label{lem:size_k-configu}
Let $1\le k \le t$ and $m\ge 2$. If $\mathcal{R}=\{\mathcal{R}_1, \ldots,\mathcal{R}_m\}$ is a minimal forbidden $(k,t)$-configuration, then
\begin{equation}\label{equa:value_u_{k,t}}
	\Big|\bigcup_{j=1}^m\mathcal{R}_j \Big| \le 	u_{k,t} := \max\left\{2t, k-1+\floor{\frac{(t-k+3)^2}{4}} \right\}.
\end{equation}
\end{lemma}
\begin{proof}
If $m=2$, then by Definition~\ref{def:forbidden-k-configu}(a), $\big|\bigcup_{j=1}^m\mathcal{R}_j \big|=|\mathcal R_1\cup \mathcal R_2|\le 2t$. 
Thus, it remains to consider $m\geq 3$.
By Lemma~\ref{lem:m>2-configu}, we have $\Big|\bigcup_{j=1}^m\mathcal{R}_j \Big| \le f_{k,t}(m)$, and 
\begin{align*}\label{eq:f-max}
	f_{k,t}(m)=	k-1+m(t-k+3-m)\leq k-1+\frac{(t-k+3)^2}{4},
\end{align*}
where the inequality follows by taking $m= \frac{t-k+3}{2}$.
Since the union size is integral, the preceding bound gives $\bigl|\bigcup_{j=1}^m\mathcal R_j\bigr| \leq k-1+\lfloor(t-k+3)^2/4\rfloor$.
Together  with	the case $m=2$, this proves \eqref{equa:value_u_{k,t}}.	
\end{proof}

We remark that for $k=1$,  our bound on the union size of minimal $(k,t)$-forbidden configurations implies the known bound for $t$-MIPPCs (e.g. \cite{Gu-C-K-Miao}), namely, $u_{1,t}=\lfloor (t/2+1)^2\rfloor$. For $k=t$, it also implies the upper bound $u_{t,t}=2t$ on the union size of forbidden configurations for $\bar t$-SCs (e.g. \cite{Blackburn-15,Cheng-Miao}). 
More generally, the bound on $u_{k,t}$ established in Lemma~\ref{lem:size_k-configu} quantifies the union size of minimal $(k,t)$-forbidden configurations for $(k,t)$-PACCs for all $1\le k\le t$.

\subsection{Forbidden configurations and PACCs}
We now establish the following equivalent relationship between PACCs and minimal forbidden configurations. 
	
\begin{proposition}\label{pro:forbidden-pacc}
Let $1\le k\le t$. An $(n, M, q)$ code $\mathcal{C}$ is a $(k,t)$-PACC if and only if $\mathcal{C}$ contains no minimal forbidden $(k,t)$-configuration of union size at most $u_{k,t}$, where $u_{k,t}$ is defined in (\ref{equa:value_u_{k,t}}).
\end{proposition}
\begin{proof}
Suppose that $\mathcal C$ is a $(k,t)$-PACC and, to the contrary, that it contains a minimal  forbidden $(k,t)$-configuration $\mathcal{R}=\{\mathcal{R}_1, \ldots,\mathcal{R}_m\}$. 
Without loss of generality, assume that $\mathcal{R}_1$ has maximum cardinality among the members of $\mathcal{R}$, and set  $\mathcal S=\operatorname{desc} (\mathcal{R}_1)$.
Since all members of $\mathcal R$ have the same descendant and cardinality at most $t$, $\mathcal{R}_j\in \mathcal P_t(\mathcal S)$ for each $j\in[m]$. 
Thus by Definition~\ref{def:forbidden-k-configu}(c),
$$\Big| \bigcap_{\mathcal{C}'\in \mathcal{P}_t(\mathcal{S})} \mathcal{C}' \Big| \le \Big|\bigcap_{j=1}^m \mathcal{R}_j \Big| \le \min\{k,|\mathcal{R}_1|\}-1,$$ 
which violates the PACC property in Definition~\ref{DEF:PACC-1} for $\mathcal{S}=\operatorname{desc}(\mathcal{R}_1)$.
Therefore, a $(k,t)$-PACC contains no (minimal) forbidden $(k,t)$-configuration.
		
Conversely, suppose that $\mathcal{C}$ is not a $(k,t)$-PACC. Then there exists  $\mathcal{C}_0\subseteq \mathcal{C}$ with $1\le |\mathcal{C}_0|\leq t$ and $\mathcal{S}=\operatorname{desc}(\mathcal{C}_0)$ such that 
$$\Big| \bigcap_{\mathcal{C}'\in \mathcal{P}_{t}(\mathcal{S})} \mathcal{C}' \Big| \le  \min\{k,|\mathcal{C}_0|\}-1\le \min\left\{k,\max \limits_{\mathcal{C}'\in \mathcal{P}_{t}(\mathcal{S})}|\mathcal{C}'| \right\}-1,$$
where the second inequality holds since $\mathcal C_0\in \mathcal P_t(\mathcal S)$. 
This implies that $\mathcal P_t(\mathcal S)$ is a forbidden $(k,t)$-configuration, 
since its members have cardinality at most $t$ and the same descendant $\mathcal S$. 
Let $\mathcal{P}_{t}(\mathcal{S})=\{\mathcal{R}_1, \ldots,\mathcal{R}_m\}$.
If $m=2$, it is clear that $\mathcal{P}_{t}(\mathcal{S})$ is  a minimal forbidden configuration. If $m\ge 3$,
since $\mathcal{P}_{t}(\mathcal{S})$ is finite, repeatedly removing its members yields a minimal forbidden $(k,t)$-configuration. By Lemma \ref{lem:size_k-configu}, its union size is at most $u_{k,t}$, a contradiction. 
\end{proof}

\section{Lower bound for binary PACCs}
\label{Sec:lower-bound-Binary-PACC}
In this section, we establish a new general lower bound for binary $(k,t)$-PACCs via random coding together with the forbidden-configuration characterization.
The bound applies to all $1\le k\le t$ and, in particular, improves upon the best-known results for the special cases $k=1$ (i.e., $t$-MIPPCs) and $k=t$ (i.e., $\bar{t}$-SCs).


\subsection{Constant-weight random coding}
\label{subsec:pacc-lb:framework}
We first randomly construct a constant-weight matrix $\mathcal{C}$ and then establish a general upper bound on the probability that a sub-matrix of $\mathcal{C}$ forms a forbidden configuration.

Let $\theta\in(0,1)$, $w_n=\lfloor\theta n\rfloor$ and $\theta_n=w_n/n$. 
Choose $\mathbf c_1,\ldots,\mathbf c_M$ independently and uniformly, with replacement, from $\mathcal L(n,w_n)=\{\mathbf c\in\{0,1\}^n:\operatorname{wt}(\mathbf c)=w_n\}$,
where $\operatorname{wt}(\mathbf c)=|\{i\in[n]:\mathbf c(i)\ne 0\}|$ denotes the weight of $\boldsymbol c$. 
Then $\mathcal C=(\mathbf c_1,\ldots,\mathbf c_M)$ is a constant-weight random $n\times M$  binary matrix with column weight $w_n$. 
For $J\subseteq[M]$, let $\mathcal C_J=\{\mathbf c_v:v\in J\}$ and $\mathcal C_J(i)=\{\mathbf c_v(i):v\in J\}$. 

Let $2\le m\le s\le M$ and $t\ge2$ be integers.
For any $s$ columns of $\mathcal{C}$, relabel their indices by $[s]$.
An \emph{$(s,m,t)$-index pattern} is a tuple $\mathcal J=(J_1,\ldots,J_m)$ such that $\forall\, \ell, \ell'\in [m]$, $J_\ell\subseteq [s]$,  $1\le|J_\ell|\le t$, $J_\ell\ne J_{\ell'}$ for $\ell\ne \ell'$, and $s(\mathcal J):=\big|\bigcup_{\ell=1}^mJ_\ell\big|=s$.
Let $\mathcal B_{\mathcal J}$ denote the event that $\mathcal C_{J_1},\ldots,\mathcal C_{J_m}$ have the same descendant.
For $i\in [n]$, let $\mathcal B_{\mathcal J,i}$ denote the event that $\mathcal C_{J_1}(i)=\cdots=\mathcal C_{J_m}(i)$.
In particular, $\mathcal B_{\mathcal J}=\bigcap_{i=1}^n\mathcal B_{\mathcal J,i}$.

In the following, we aim to estimate the probability of $\mathcal B_{\mathcal J}$, denoted by $\Pr_{\mathrm{cw}}[\mathcal B_{\mathcal J}]$, where $\Pr_{\mathrm{cw}}$ denotes the probability under the constant-weight ensemble. 
Since the entries within each constant-weight column of $\mathcal{C}$ are dependent, we introduce an auxiliary random matrix $\Gamma$, whose entries are independent and follow a specifically designed probability distribution, to facilitate the estimation of $\Pr_{\mathrm{cw}}[\mathcal B_{\mathcal J}]$.

Let $\mathbf{U}=(U_0, U_1, U_2)$ be a pairwise disjoint decomposition of $[s]$ such that $U_0, U_1, U_2\subseteq [s]$ and $|U_0|+|U_1|+|U_2|=s$. 

\textbf{Auxiliary random matrix.} 
For every $\boldsymbol p=(p_0,p_1,p_2)\in(0,1)^3$, let $\Gamma_{\boldsymbol p,\mathbf U}=(\Gamma_{i,j})$ be an $n\times s$ random binary matrix  with mutually independent entries such that $\Pr[\Gamma_{i,j}=1]=p_z$ for $i\in [n]$, $j\in U_z$, and $z\in\{0,1,2\}$.

For $J\subseteq[s]$ and $i\in[n]$, let $\Gamma_J(i):=\{\Gamma_{i,j}:j\in J\}$. For $i\in [n]$, let  $\mathcal B_{\mathcal J,i}^{(\Gamma)}$ denote the event
$\Gamma_{J_1}(i)=\cdots=\Gamma_{J_m}(i)$. Let $\mathcal B_{\mathcal J}^{(\Gamma)}$ denote the event that 
$\mathcal B_{\mathcal J,i}^{(\Gamma)}$ holds for all $i\in[n]$.
Namely, $\mathcal B_{\mathcal J}^{(\Gamma)}=\bigcap_{i=1}^n\mathcal B_{\mathcal J,i}^{(\Gamma)}$. 
Denote $h_2(x)=-x\log_2x-(1-x)\log_2(1-x)$ and $D_2(x\|p)=x\log_2(x/p)+(1-x)\log_2((1-x)/(1-p))$, with $0\log_20=0$.

\begin{lemma}\label{lem:conditioning} 
Let $\mathcal C$ be a constant-weight random $n\times M$  binary matrix with column weight $w_n$, and $\theta_n=w_n/n$. 
Let $\mathcal J=(J_1,\ldots,J_m)$ be an $(s,m,t)$-index pattern
and $\mathbf{U}=(U_0, U_1, U_2)$ be a pairwise disjoint decomposition of $[s]$.
Suppose there exists a function $F:(0,1)^3\to(0,1]$ such that,
for every $\boldsymbol p=(p_0,p_1,p_2)\in(0,1)^3$ and $i\in[n]$, the auxiliary random matrix $\Gamma_{\boldsymbol p,\mathbf U}$ satisfies $\Pr\big[\mathcal B_{\mathcal J,i}^{(\Gamma)}\big]\le F(\boldsymbol p)$.
Then
\begin{equation}\label{eq:pr-cw-bad}
 \Pr\nolimits_{\mathrm{cw}}[\mathcal B_{\mathcal J}] \leq(n+1)^{s}2^{-nE(\mathbf{U},F;\theta_n)},
\end{equation}
where 
\begin{equation}\label{eq:general-exponent}
 E(\mathbf{U},F;\theta):= \sup_{\boldsymbol p\in(0,1)^3}
 \left\{-\log_2 F(\boldsymbol p)-\sum_{z=0}^2 |U_z| \cdot D_2(\theta \|p_z)\right\}.
\end{equation}
\end{lemma}
\begin{proof}
Let $N_{\mathcal J}$ denote the number of $n\times s$ binary matrices in $\mathcal L(n,w_n)^s$ whose column subsets indexed by $J_1,\ldots,J_m$ have the same descendant.
Note that $\mathcal B_{\mathcal J}$ occurs if and only if the selected $s$-column submatrix of $\mathcal C$ is one of these $N_{\mathcal J}$ matrices.
Since the $s$ columns are chosen independently and uniformly from $\mathcal L(n,w_n)$ under the constant-weight ensemble, we have $\Pr_{\mathrm{cw}}[\mathcal B_{\mathcal J}]= \frac{N_{\mathcal J}}{{\binom n{w_n}}^s}$.

Let  $\mathsf W_n^{(\Gamma)}$ denote the event that all $s$ columns of $\Gamma_{\boldsymbol p,\mathbf U}$ have weight $w_n$, i.e., $\sum_{i=1}^{n}\Gamma_{i,j}=w_n$ for all $j\in[s]$. 
Since $\mathsf W_n^{(\Gamma)}$ contains ${\binom n{w_n}}^s$ matrices, of which exactly $N_{\mathcal J}$ satisfy $\mathcal B_{\mathcal J}^{(\Gamma)}$, we have
$$\Pr[\mathcal B_{\mathcal J}^{(\Gamma)}\mid\mathsf W_n^{(\Gamma)}] =\frac{\Pr[\mathcal B_{\mathcal J}^{(\Gamma)}\cap\mathsf W_n^{(\Gamma)}]}{\Pr[\mathsf W_n^{(\Gamma)}]}
=\frac{N_{\mathcal J}}{{\binom n{w_n}}^s}=\Pr_{\mathrm{cw}}[\mathcal B_{\mathcal J}].$$

Next, by independence of the columns in $\Gamma_{\boldsymbol p,\mathbf U}$ under the auxiliary ensemble and  $\sum_{z=0}^{2}|U_z|=s$, we have 
$$ \Pr[\mathsf W_n^{(\Gamma)}]=\prod_{z=0}^2 \left[\binom n{w_n}p_z^{w_n}(1-p_z)^{n-w_n}\right]^{|U_z|}
 \geq(n+1)^{-s}2^{-n\sum_{z=0}^2|U_z|\cdot D_2(\theta_n\|p_z)},$$
where the inequality follows from $\binom n{w_n}\geq2^{nh_2(\theta_n)}/(n+1)$ and $p_z^{w_n}(1-p_z)^{n-w_n}=2^{-n[h_2(\theta_n)+D_2(\theta_n\| p_z)]}$. 
Since the rows of $\Gamma$ are independent under the auxiliary ensemble, 
the events $\mathcal B_{\mathcal J,1}^{(\Gamma)},\ldots,\mathcal B_{\mathcal J,n}^{(\Gamma)}$ are independent.  Thus, by the assumption on $F$,
$\Pr[\mathcal B_{\mathcal J}^{(\Gamma)}]=\prod_{i=1}^n\Pr[\mathcal B_{\mathcal J,i}^{(\Gamma)}]\leq F(\boldsymbol p)^n.$
Consequently,
\begin{align*}
	\Pr\nolimits_{\mathrm{cw}}[\mathcal B_{\mathcal J}]
	&=\Pr[\mathcal B_{\mathcal J}^{(\Gamma)}\mid\mathsf W_n^{(\Gamma)}]
    \leq\frac{\Pr[\mathcal B_{\mathcal J}^{(\Gamma)}]}{\Pr[\mathsf W_n^{(\Gamma)}]}
    \leq\frac{F(\boldsymbol p)^n}{\Pr[\mathsf W_n^{(\Gamma)}]}
	\leq(n+1)^s2^{-n[-\log_2F(\boldsymbol p)
		-\sum_{z=0}^2|U_z|\cdot D_2(\theta_n\|p_z)]}.
\end{align*}
Since this bound holds for every $\boldsymbol p\in(0,1)^3$, optimizing over $\boldsymbol p$ and using the definition of $E(\mathbf{U},F;\theta)$ gives the claimed bound. 
\end{proof}

To apply Lemma~\ref{lem:conditioning} to derive lower bounds for binary PACCs,
we will establish upper bounds on $\Pr\big[\mathcal B_{\mathcal J,i}^{(\Gamma)}\big]$ for different $(s,m,t)$-index patterns $\mathcal{J}$. In the following subsections, we treat the cases $m=2$ and $m\ge 3$ separately.

\subsection{Two-member configurations}
\label{subsec:pacc-lb:pairs}
Let $\mathcal J=(J_1,J_2)$ be an $(s,2,t)$-index pattern. Denote $\alpha_0=|J_1\cap J_2|$, $\alpha_1=|J_1\setminus J_2|$, and $\alpha_2=|J_2\setminus J_1|$, labeling the sets so that $\alpha_1\leq \alpha_2$. 
According to Definition \ref{def:forbidden-k-configu}, 
every two-member forbidden $(k,t)$-configuration $\{\mathcal{C}_{J_1}, \mathcal{C}_{J_2}\}$ 
gives $(\alpha_0,\alpha_1,\alpha_2)\in\mathcal T_{k,t}$, where
\begin{equation}\label{pacc-lb:pair-types}
 \mathcal T_{k,t}:=\{(\alpha_0,\alpha_1,\alpha_2)\in\mathbb Z_{\geq0}^3:
 \alpha_0\leq k-1,\ \alpha_2\geq1,\  1\leq \alpha_0+\alpha_1\leq \alpha_0+\alpha_2\leq t\}. 
\end{equation}

\begin{lemma}\label{lem:binary-lb-pair}
Let $\mathcal J=(J_1,J_2)$ be an $(s,2,t)$-index pattern and $\mathbf{U}=(J_1\cap J_2,\,J_1\setminus J_2,\,J_2\setminus J_1)$ be a decomposition of $[s]$, with sizes $(\alpha_0,\alpha_1,\alpha_2)\in\mathcal T_{k,t}$.
For $\boldsymbol p=(p_0,p_1,p_2)\in(0,1)^3$, 
let $\Gamma_{\boldsymbol{p}, \mathbf{U}}=(\Gamma_{i,j})$ be an auxiliary $n\times s$ binary random matrix.
Then $\forall \,i\in [n]$, $\Pr\big[\mathcal B_{\mathcal J,i}^{(\Gamma)}\big]=F_2(\alpha_0,\alpha_1,\alpha_2;\boldsymbol p),$ where 
\begin{equation}\label{eq:pair-prob}
F_2(\alpha_0,\alpha_1,\alpha_2;\boldsymbol p):=
\begin{cases}
  1-p_{0}^{\alpha_0}\left(p_{1}^{\alpha_1}+p_{2}^{\alpha_2} -2p_{1}^{\alpha_1}p_{2}^{\alpha_2}\right) -\overline{p}_0^{\alpha_0}(\overline{p}_1^{\alpha_1}+\overline{p}_2^{\alpha_2}-2\overline{p}_1^{\alpha_1}\overline{p}_2^{\alpha_2}),	& \alpha_0\geq1,\\[2ex]
  p_{1}^{\alpha_1}p_{2}^{\alpha_2}+\overline{p}_{1}^{\alpha_1}\overline{p}_{2}^{\alpha_2}
		+\bigl(1-p_1^{\alpha_1}-\overline{p}_1^{\alpha_1}\bigr)\bigl(1-p_2^{\alpha_2}-\overline{p}_2^{\alpha_2}\bigr),& \alpha_0=0,
\end{cases}
\end{equation}
where $\overline{p}_z=1-p_z$ for $z=\{0,1,2\}$.
\end{lemma}
\begin{proof}
First consider $\alpha_0\geq1$. For any $i\in[n]$, if $\Gamma_{J_1\cap J_2}(i)=\{0,1\}$, then $\Gamma_{J_1}(i)=\Gamma_{J_2}(i)=\{0,1\}$. If $\Gamma_{J_1\cap J_2}(i)=\{ 1 \}$, 
then $\Gamma_{J_1}(i)$ and $\Gamma_{J_2}(i)$ differ precisely when $0$ appears in exactly one of the exclusive sets $J_1\setminus J_2$ and $J_2\setminus J_1$. Thus $\Pr[\Gamma_{J_1}(i)\neq \Gamma_{J_2}(i)]= p_{0}^{\alpha_0}(p_{1}^{\alpha_1}(1-p_{2}^{\alpha_2})+p_{2}^{\alpha_2}(1-p_{1}^{\alpha_1}))$.
The same argument applies for $\Gamma_{J_1\cap J_2}(i)=\{ 0\}$.
Taking the complement gives the first case of \eqref{eq:pair-prob}.

Now suppose that $\alpha_0=0$. Then the two sets $J_1\setminus J_2=J_1$ and $J_2\setminus J_1=J_2$ are nonempty. Equality $\Gamma_{J_1}(i)=\Gamma_{J_2}(i)$ occurs when the two symbol sets are both $\{0\}$, both $\{1\}$, or both $\{0,1\}$, these three cases give the second expression in \eqref{eq:pair-prob}.
\end{proof}

\subsection{Configurations with at least three members}
\label{subsec:pacc-lb:multiple}
Let $\mathcal J=(J_1,J_2,\ldots,J_m)$ be the corresponding $(s,m,t)$-index pattern of a minimal  forbidden $(k,t)$-configuration $\{\mathcal{C}_{J_1}, \mathcal{C}_{J_2}, \ldots,\mathcal{C}_{J_m}\}$ with $m\ge 3$. 
To construct an auxiliary random matrix, we first decompose the index set $[s]$ according to the number of sets among $J_1,J_2,\ldots,J_m$ that contain each index. Specifically, let
\begin{equation}\label{eq:pacc-index-decomp}
 I:=\bigcap_{\ell=1}^mJ_\ell,\qquad
 B_\ell:=\Bigl(\bigcap_{1\le \ell'\le m, \atop \ell'\neq \ell}J_{\ell'}\Bigr)\setminus I,\qquad
 D:=[s]\setminus\Bigl(I\cup\bigcup_{\ell=1}^mB_\ell\Bigr).
\end{equation}
The sets $I,B_1,\ldots,B_m,D$ are pairwise disjoint and their union is $[s]$. By construction, each index in $I$ belongs to all $J_{\ell}$, each index in $B_\ell$ belongs to every $J_{\ell'}$ except $J_\ell$, and each index in $D$ belongs to at least one and at most $m-2$ of the sets $J_1,\ldots,J_m$.

Let  $a=|I|$, $b=\sum^m_{\ell=1}|B_\ell|$, $d=|D|$. 
Then $s=a+b+d$.
By Lemma~\ref{lem:m>2-configu},  $m\le t-k+2$ and $k+m-1\leq a+b+d \leq f_{k,t}(m)$, where $f_{k,t}(m)=-m^2+(t-k+3)m+k-1$.
Moreover, minimality gives $a\leq k-1$, $a+|B_\ell|=|\bigcap_{\ell'\neq \ell}J_{\ell'}|\geq k$ for every $\ell\in[m]$, implying $b\geq m(k-a)$.  Counting incidences gives $ma+(m-1)b+d\leq mt$ since $|J_\ell|\le t$.
Accordingly, define
\begin{equation}\label{eq:Gkt}
	\mathcal G_{k,t}:=	\left\{
	\begin{aligned}
	(m,a,b,d)\in\mathbb Z_{\geq0}^4:\;&	3\le m\le t-k+2,\quad 0\leq a\leq k-1,\quad	b\geq m(k-a), \\
		 	&	d\leq m(t-a)-(m-1)b,\quad 	k+m-1\leq a+b+d \leq f_{k,t}(m)
	\end{aligned}
	\right\}.
\end{equation}
Every minimal forbidden $(k,t)$-configuration with $m\geq3$ gives $(m,a,b,d)\in\mathcal G_{k,t}$.

Since the sets $D\cap J_\ell$ may overlap, the corresponding events are not necessarily independent. We first establish a probability bound that accounts for this dependence.

\begin{lemma}\label{lem:coverage-D}
Let $\mathcal J=(J_1,J_2,\ldots,J_m)$ be an $(s,m,t)$-index pattern and $\mathbf{U}=(I,\,\bigcup_{\ell=1}^m B_\ell,\,D)$ be a decomposition of $[s]$, with sizes $a,b,d$ and $(m,a,b,d)\in\mathcal G_{k,t}$. 
For $\boldsymbol p=(p_0,p_1,p_2)\in(0,1)^3$, 
let $\Gamma_{\boldsymbol{p}, \mathbf{U}}=(\Gamma_{i,j})$ be an auxiliary binary $n\times s$ random matrix.
For $i\in [n]$, let $\mathcal B_{D}$ be the event that for each $\ell\in[m]$, $\Gamma_{D\cap J_\ell}(i)$ contains the symbol $0$. 
Then $\Pr[\mathcal B_{D}]\le F_D(m,a,b,d;p_2)$, 
where 
\begin{equation}\label{eq:Pi-cov}
F_D(m,a,b,d;p_2):=	\min\left\{	\max_{\boldsymbol\rho\in\Phi} \sum_{h=0}^d N_h(\boldsymbol\rho)(1-p_2)^h p_2^{d-h},
\Big[ \prod_{\ell=0}^{m-1}	\left(1-p_2^{\lfloor(L+\ell)/m\rfloor}\right)\Big]^{1/(m-2)}	\right\}
\end{equation}
for $d\geq2$, and $F_D(m,a,b,d;p_2)=0$ for $d\leq1$. 
Here, $L=\min\{m(t-a)-(m-1)b,(m-2)d\}$,
$$\Phi:=\Big\{\boldsymbol\rho=(\rho_1,\ldots,\rho_d)\in[m-2]^d:\sum_{j=1}^d\rho_j=L \Big\},$$
and for $\boldsymbol\rho\in\Phi$ and $0\leq h\leq d$, 
$N_h(\boldsymbol\rho):=\Big|\Big\{S\subseteq[d]:|S|=h,\; \sum_{j\in S}\rho_j\geq m\Big\}\Big|.$
\end{lemma}

The proof of Lemma~\ref{lem:coverage-D} is provided in Appendix~\ref{app:probabi-lemma-lower}. We now use this result to bound the probability of $\mathcal B_{\mathcal J,i}^{(\Gamma)}$.

\begin{lemma}\label{lem:pr-SJ-BJ-incidence}
Let $\mathcal J=(J_1,J_2,\ldots,J_m)$ be an $(s,m,t)$-index pattern and $\mathbf{U}=(I,\,\bigcup_{\ell=1}^m B_\ell,\,D)$ be a decomposition of $[s]$, with sizes $a,b,d$ and $(m,a,b,d)\in\mathcal G_{k,t}$.
Suppose that $|B_\ell|\ge k-a$ for every $\ell\in[m]$. 
For $\boldsymbol p=(p_0,p_1,p_2)\in(0,1)^3$, 
let $\Gamma_{\boldsymbol{p}, \mathbf{U}}=(\Gamma_{i,j})$ be an auxiliary binary $n\times s$ random matrix.
For $i\in [n]$, let $\mathcal S_{\mathcal J}$ denote the event that for some $\ell\in[m]$, $\Gamma_{J_\ell}(i)=\{1\}$. Then $\Pr\big[\mathcal S_{\mathcal J}\big]\geq\mu(\boldsymbol p)$ and 
$\Pr\big[\mathcal B_{\mathcal J,i}^{(\Gamma)}\big]\leq F_{\ge3}(m,a,b,d;\boldsymbol p)$,
where
\begin{equation}\label{eq:absence-bound}
\mu(\boldsymbol p):=p_0^a\Big[  p_1^b\big(1-F_D(m,a,b,d;p_2)\big) +
	\min_{\substack{ \sum_{\ell=1}^m\beta_\ell=b\\
              \beta_\ell\in\mathbb Z, \, \forall \ell\in[m]\\ 
			\beta_\ell\geq \max\{k-a,a+b-t\}	}}
	\sum_{\ell=1}^m \big(p_1^{b-\beta_\ell}-p_1^b\big) p_2^{\min\{d,t-a-b+\beta_\ell\}} \Big]
\end{equation}
with $F_D(m,a,b,d;p_2)$ defined in \eqref{eq:Pi-cov}, and 
\begin{equation}\label{eq:row-pr-Bj}
F_{\ge3}(m,a,b,d;\boldsymbol p):= \min\left\{1,\ (1-p_0)^a(1-p_1)^b(1-p_2)^d+p_0^ap_1^bp_2^d
+1-\mu(\boldsymbol p)-\mu(\mathbf1-\boldsymbol p) \right\},
\end{equation}
with $\mathbf1-\boldsymbol p=(1-p_0,1-p_1,1-p_2)$.
\end{lemma}

The proof of Lemma~\ref{lem:pr-SJ-BJ-incidence} is also provided in Appendix~\ref{app:probabi-lemma-lower}.

\subsection{Achievable rate of binary PACCs}
\label{subsec:2lb-achievable-rate}
Combining Lemmas~\ref{lem:conditioning},~\ref{lem:binary-lb-pair}, and \ref{lem:pr-SJ-BJ-incidence}, we obtain upper bounds on $\Pr_{\mathrm{cw}}[\mathcal B_{\mathcal J}]$ for all index patterns associated with minimal forbidden configurations. Applying expurgation yields the following lower bound for binary PACCs.

\begin{theorem}\label{thm:pacc-2lower-cw}
For integers $t\geq2$ and $1\leq k\leq t$,
\begin{equation}\label{eq:pacc2-lb:rate-bound}
R_{\mathrm{PACC}}(k,t)	\geq\sup_{0<\theta\leq1/2}
\min\left\{	\min_{(\alpha_0,\alpha_1,\alpha_2)\in\mathcal T_{k,t}}	\frac{E_2(\alpha_0,\alpha_1,\alpha_2;\theta)}{\alpha_0+\alpha_1+\alpha_2-1},
		\quad \min_{(m,a,b,d)\in\mathcal G_{k,t}}\frac{E_{\ge3}(m,a,b,d ;\theta)}{a+b+d-1}	\right\},
\end{equation}
where $\mathcal T_{k,t}$ and $\mathcal G_{k,t}$ are defined in~\eqref{pacc-lb:pair-types} and~\eqref{eq:Gkt}, respectively, and 
\begin{align*}
    E_2(\alpha_0,\alpha_1,\alpha_2;\theta)
    &= \sup_{\boldsymbol p=(p_0,p_1,p_2)\in(0,1)^3}
 \left\{-\log_2 F_2(\alpha_0,\alpha_1,\alpha_2;\,\boldsymbol p) -\alpha_0D_2(\theta\|p_0)-\alpha_1D_2(\theta\|p_1)-\alpha_2D_2(\theta\|p_2)\right\},\\
 E_{\ge3}(m,a,b,d ;\theta)&= \sup_{\boldsymbol p=(p_0,p_1,p_2)\in(0,1)^3}
 \left\{-\log_2 F_{\ge3}(m,a,b,d;\,\boldsymbol p) -aD_2(\theta\|p_0)-bD_2(\theta\|p_1)-dD_2(\theta\|p_2)\right\}
\end{align*}
with $F_2(\alpha_0,\alpha_1,\alpha_2;\,\boldsymbol p)$ and  $F_{\ge3}(m,a,b,d;\,\boldsymbol p)$ defined in \eqref{eq:pair-prob}  and \eqref{eq:row-pr-Bj}, respectively. 
By convention, $\min\emptyset=+\infty$.
\end{theorem}
\begin{proof}
Let $0<\theta\le 1/2$ and let $R>0$ satisfy
	$$	R<	\min\left\{	\min_{(\alpha_0,\alpha_1,\alpha_2)\in\mathcal T_{k,t}}	\frac{E_2(\alpha_0,\alpha_1,\alpha_2;\theta)}{\alpha_0+\alpha_1+\alpha_2-1},
		\quad \min_{(m,a,b,d)\in\mathcal G_{k,t}}\frac{E_{\ge3}(m,a,b,d ;\theta)}{a+b+d-1}	\right\},$$
and 
$$\eta'=\min\left\{	\min_{(\alpha_0,\alpha_1,\alpha_2)\in\mathcal T_{k,t}}	\bigl(E_2(\alpha_0,\alpha_1,\alpha_2;\theta)-(
\sum^2_{i=0} \alpha_i-1)R\bigr),
	\;	\min_{(m,a,b,d)\in\mathcal G_{k,t}}	\bigl(E_{\ge3}(m,a,b,d ;\theta)-(a+b+d-1)R\bigr)	\right\},$$
where $\eta'>0$ and let $\eta=\eta'/4$. 
	
Let $M=\lfloor2^{nR}\rfloor$, $w_n=\lfloor n\theta\rfloor$ and $\theta_n=w_n/n$. 
Choose $M$ codewords	$\mathbf c_1,\ldots,\mathbf c_M$ 	independently and uniformly, with replacement, from  the set of binary vectors of length $n$ and weight $w_n$. Let $\mathcal C=(\mathbf c_1,\ldots,\mathbf c_M)$.

Consider an $(s,m,t)$-index pattern $\mathcal J=(J_1,\ldots,J_m)$ associated with a minimal forbidden $(k,t)$-configuration.
An injection $\varphi:[s]\to[M]$ is called \emph{$\mathcal J$-bad} if 
$\operatorname{desc}(\mathcal C_{\varphi(J_1)})=\cdots=\operatorname{desc}(\mathcal C_{\varphi(J_m)}).$ Equivalently, $\mathcal B_{\mathcal J}$ occurs for the columns  $\mathbf c_{\varphi(1)},\ldots, \mathbf c_{\varphi(s)}$.
For $m\ge3$, minimality ensures that $|B_\ell|\ge k-a$ for every $\ell\in[m]$. 
By Lemma~\ref{lem:conditioning} together with Lemmas~\ref{lem:binary-lb-pair} and~\ref{lem:pr-SJ-BJ-incidence}, for every such $\mathcal J$ and injection $\varphi$,
\begin{align*}\label{eq:cw-two1}
\Pr\nolimits_{\rm cw}[\varphi \text{ is $\mathcal J$-bad}]=\Pr\nolimits_{\rm cw}[\mathcal B_{\mathcal J}]\le
\begin{cases}
(n+1)^{s}2^{-nE_2(\alpha_0,\alpha_1,\alpha_2;\,\theta_n)}, & m=2,\\[2pt]
(n+1)^{s}2^{-nE_{\ge3}(m,a,b,d;\,\theta_n)}, & m\ge 3.
\end{cases}
\end{align*}
Since $\theta_n\to\theta$,  the choice of $R$ and $\eta$ ensures that, for all sufficiently large $n$, the corresponding exponent $E_2$ or $E_{\ge3}$ are at least $(s-1)R+\eta$. Thus 
\begin{equation}\label{eq:pacc-cw-bad-prob}
\Pr\nolimits_{\rm cw}[\varphi \text{ is $\mathcal J$-bad}]=\Pr\nolimits_{\mathrm{cw}}[\mathcal B_{\mathcal J}] \leq (n+1)^{s} 2^{-n[(s-1)R+\eta]}.
\end{equation}
Here $s=\alpha_0+\alpha_1+\alpha_2$ for an $(s,2,t)$-index pattern with $(\alpha_0,\alpha_1,\alpha_2)\in\mathcal T_{k,t}$, and $s=a+b+d$ for an $(s,m,t)$-index pattern with  $(m,a,b,d)\in\mathcal G_{k,t}$.

Let $Z$ denote the total number of $\mathcal J$-bad injections, summed over all index patterns $\mathcal J$ associated with minimal forbidden 
$(k,t)$-configurations.	
For fixed $k$ and $t$, there are only finitely many index patterns since
$s\le u_{k,t}$ by Lemma \ref{lem:size_k-configu} and $m\le t-k+2$ by Lemma \ref{lem:m>2-configu}. Each pattern $\mathcal J$ admits at most $M^{s(\mathcal J)}$ injections.	Using \eqref{eq:pacc-cw-bad-prob} and $M\leq2^{nR}$, we obtain	
\begin{align*}
\mathbb E[Z]\leq \sum_{\mathcal J}M^{s(\mathcal J)}	(n+1)^{s(\mathcal J)}		2^{-n[(s(\mathcal J)-1)R+\eta]} \leq \kappa_{k,t}M(n+1)^{u_{k,t}}2^{-n\eta}=o(M),
\end{align*}
where $\kappa_{k,t}$ depends only on $k$ and $t$.

Since $\mathbb E[Z]=o(M)$, there exists $\mathcal C$ with $Z=o(M)$.
For each bad injection in $\mathcal C$, select one column from its image in $[M]$ and delete all selected columns. At most $Z$ columns are deleted, and no bad injection remains in the retained matrix. Let $\mathcal C^*$ denote the retained columns, then $\mathcal C^*$ has at least $M-Z=(1-o(1))M$ columns. 

The columns in $\mathcal C^*$ are distinct, since two identical columns would give a surviving bad injection of type $(0,1,1)\in\mathcal T_{k,t}$.	
Suppose that $\mathcal C^*$ contains a minimal forbidden $(k,t)$-configuration.	If it has two members, its type belongs to $\mathcal T_{k,t}$. If it has at least three members, its associated tuple belongs to $\mathcal G_{k,t}$ in \eqref{eq:Gkt} by Lemma~\ref{lem:m>2-configu} and minimality. In either case its members determine a surviving bad injection, a contradiction. Thus $\mathcal C^*$ contains no minimal forbidden $(k,t)$-configuration and is therefore a $(k,t)$-PACC by Proposition~\ref{pro:forbidden-pacc}.
	
Finally, $\log_2|\mathcal C^*|/n\geq R-o(1)$, and thus $R_{\mathrm{PACC}}(k,t)\geq R$. Letting $R$ approach the inner minimum in  \eqref{eq:pacc2-lb:rate-bound}  gives the claimed bound for  the fixed $\theta$. Taking the supremum over $0<\theta\leq1/2$ completes the proof.
\end{proof}

\begin{table*}[h] \small 
	\caption{Numerical lower bounds from Theorem~\ref{thm:pacc-2lower-cw} for binary $(k,t)$-PACCs, $3\le t\le 12$.}
	\label{tab:binary-pacc_lower_bounds}
	\centering
	\setlength{\tabcolsep}{3.8pt}
	\begin{tabular}{c|cccccccccc}
	\hline
	\diagbox[width=1.8cm,height=0.5cm]{$k$}{$t$} & 3 & 4 & 5 & 6 & 7 & 8 & 9 & 10 & 11 & 12 \\
	\hline
    $t$-MIPPC~\cite{Yang-Gu-Zhang-23ISIT} & 0.14861 & 0.08906 &  0.06354 & 0.04594 & 0.03597 & 0.02829 & 0.02331 & 0.01924 & 0.01638 & 0.01396 \\  \hline
	1 &  \textbf{0.20563} &  \textbf{0.14312} & \textbf{0.11112} & \textbf{0.09090} & \textbf{0.07692} & \textbf{0.06666} & \textbf{0.05882} & \textbf{0.05263} & \textbf{0.04761} & \textbf{0.04297} \\
	2 & 0.19808 & 0.13642 & 0.10682 & 0.08797 & 0.07479 & 0.06505 & 0.05755 & 0.05161 & 0.04678 & 0.04277 \\
	3 & \textbf{0.15079} & 0.11940 & 0.09815 & 0.08274 & 0.07131 & 0.06257 & 0.05571 & 0.05018 & 0.04564 & 0.04184 \\
	4 & --      & \textbf{0.07998} & 0.07747 & 0.07143 & 0.06556 & 0.05894 & 0.05310 & 0.04823 & 0.04412 & 0.04064 \\
	5 & --      & --      & \textbf{0.04391} & 0.04391 & 0.04391 & 0.04391 & 0.04355 & 0.04216 & 0.04026 & 0.03814 \\
	6 & --      & --      & --      & \textbf{0.02794} & 0.02794 & 0.02794 & 0.02794 & 0.02794 & 0.02794 & 0.02793 \\
	7 & --      & --      & --      & --      & \textbf{0.01935} & 0.01935 & 0.01935 & 0.01935 & 0.01935 & 0.01935 \\
	8 & --      & --      & --      & --      & --      & \textbf{0.01420} & 0.01420 & 0.01420 & 0.01420 & 0.01420 \\
	9 & --      & --      & --      & --      & --      & --      & \textbf{0.01086} & 0.01086 & 0.01086 & 0.01086 \\
	10 & --     & --      & --      & --      & --      & --      & --      & \textbf{0.00857} & 0.00857 & 0.00857 \\
	11 & --     & --      & --      & --      & --      & --      & --      & --      & \textbf{0.00694} & 0.00694 \\
	12 & --     & --      & --      & --      & --      & --      & --      & --      & --      & \textbf{0.00573} \\
			\hline
	$\bar t$-SC~\cite{Gu-V-Miao}& 0.13834 & 0.06198 & 0.03138 & 0.02003 & 0.01402 & 0.01037 & 0.00798 & 0.00633 & 0.00514 & 0.00426 \\	\hline
	\end{tabular}
    \end{table*}
Table~\ref{tab:binary-pacc_lower_bounds} lists numerical lower bounds for binary $(k,t)$-PACCs derived from Theorem~\ref{thm:pacc-2lower-cw} for $3\le t\le12$ and $1\le k\le t$. In particular, for $k=t$, the boldface diagonal entries in Table~\ref{tab:binary-pacc_lower_bounds} improve the best-known lower bounds for binary $\bar{t}$-separable codes~\cite{Gu-V-Miao}, owing to the use of constant-weight random coding with separately optimized auxiliary probabilities. For $k=1$, the new bounds in the table also improve the best-known lower bounds for binary $t$-MIPPCs~\cite{Yang-Gu-Zhang-23ISIT}. More generally, our new bounds on PACCs bridge the gap between these two code families by covering the full range of traceability levels $1\le k\le t$.

\section{Upper bounds for binary PACCs}
\label{Sec:upper-bounds:binary_PACC}
In this section, we derive upper bounds on the rate of binary $(k,t)$-PACCs. 
We establish four families of coordinate-wise upper bounds using descendant information, modulo-two sums, their joint information, and frameproof/cover-free properties. These bounds are then combined to obtain an upper bound on the largest asymptotic rate.

Throughout this section, $t\ge 2$ and $1\le k\le t$ are fixed as $n\to\infty$.
We use $H(\cdot)$ for entropy in bits and $h_j(p_1,\ldots,p_j)=-\sum_{\ell=1}^j p_\ell\log_2p_\ell$  with $0\log_2 0=0$. In particular, $h_2(p)=-p\log_2p-(1-p)\log_2(1-p)$.

\subsection{Entropy-based properties for binary PACCs}
We first establish three properties of binary PACCs concerning subcode intersections, modulo-two sums, and cover-free projections.
For a subcode $\mathcal C_0\subseteq\mathcal C$ with $|\mathcal C_0|=a<k$, let
$ I_*\triangleq \big \{i\in[n]:\mathcal C_0(i)\ne\{0,1\} \big\}.$  
For $\mathcal C'\subseteq\mathcal C\setminus\mathcal C_0$, let
$$\bigoplus\nolimits_{I_*}(\mathcal C')\triangleq \Big(\sum_{\mathbf c\in\mathcal C'}\mathbf c(i)\Big)_{i\in I_{*}} \bmod 2 .$$ 
A binary code $\mathcal C$ is called a \emph{$t$-cover-free} code \cite{Erdos-85IJM,Kautz-Singleton-64TIT,Stinson2000CoverFree} if, for any $\mathcal C'\subseteq\mathcal C$ with $|\mathcal C'|\le t$ and any $\mathbf c\in\mathcal C\setminus\mathcal C'$, there exists $i\in[n]$ such that $\mathcal C'(i)=\{0\}$ and $\mathbf c(i)=1$.

\begin{lemma}\label{lem:common-subcode-xor}
Let $\mathcal C$ be a binary $(k,t)$-PACC of length $n$ and size $M$, and let $\mathcal C_0\subseteq\mathcal C$ with $|\mathcal C_0|=a<k$.
\begin{enumerate}
\item[(i)] If $\mathcal C_1,\ldots,\mathcal C_m$ are $ r$-subcodes of $\mathcal C\setminus\mathcal C_0$, where $1\le r\le t-a$, with $\operatorname{desc}(\mathcal C_0\cup\mathcal C_1)=\cdots= \operatorname{desc}(\mathcal C_0\cup\mathcal C_m)$, then
\begin{equation*}\label{eq:common-intersection}
\Big|\bigcap_{\ell=1}^{m}\mathcal C_\ell\Big| \ge \min\{k-a, r\}.			
\end{equation*}
\item[(ii)] For every $1\le r\le \lceil (t-a)/2\rceil$, the map $\mathcal C'\mapsto \bigoplus_{I_*}(\mathcal C')$ is injective 
for every $r$-subcode $\mathcal C'\subseteq \mathcal C\setminus\mathcal C_0$.
\item[(iii)] For $1\le a\le k-2$, project the codewords in $\mathcal C\setminus\mathcal C_0$ onto $I_*$, and complement each retained coordinate $i$ for which $\mathcal C_0(i)=\{1\}$, replacing $\mathbf c(i)$ by  $1-\mathbf c(i)$. Denote the resulting code  by $\mathcal D_{\mathcal C_0}$. Then $\mathcal D_{\mathcal C_0}$ is a binary code of length $|I_*|$ with $M-a$ words and is $(k-a-1)$-cover-free.
\end{enumerate}
\end{lemma}

The proof of Lemma~\ref{lem:common-subcode-xor} is provided in Appendix~\ref{app:pacc-binary-entropy}. Next we  use Lemma~\ref{lem:common-subcode-xor} to establish the following entropy-based properties for uniformly chosen random subcodes.
Here and throughout this section, the constants implicit in $O_{k,t}(1)$ depend only on $k$ and $t$.

\begin{lemma}\label{lem:ub-entropy}
Let $\mathcal C$ be a binary $(k,t)$-PACC of size $M\ge t$, and let $\mathcal C_0\subseteq\mathcal C$ with $|\mathcal C_0|=a<k$. For $1\le r\le t-a$, choose an $r$-subcode $\mathcal C'$ from $\mathcal C\setminus\mathcal C_0$ uniformly at random, and let	$\mathcal S=\operatorname{desc}(\mathcal C_0\cup\mathcal C')$. 
When $a=0$, let $\mathbf Y=(Y_1,\ldots,Y_n)\in\{0,1\}^n$ and $\mathbf Z=(Z_1,\ldots,Z_n)\in\{0,1,\star\}^n$, where $Y_i=|\mathcal C'(i)|-1$, and 
$Z_i=\star$ if $Y_i=0$ and $Z_i=\sum_{\mathbf c\in\mathcal C'}\mathbf c(i)\bmod 2$ otherwise.
Then
\begin{enumerate}
\vspace{2pt}
\item[(i)] 
$H(\mathcal S)\ge \min\{k-a, r\}\log_2 M-O_{k,t}(1); $
\vspace{4pt}
\item[(ii)] 
$H(\bigoplus\nolimits_{I_*}(\mathcal C'))=  r\log_2 M-O_{k,t}(1)$ for $r\le \lceil(t-a)/2\rceil;$
\vspace{4pt}
\item[(iii)]$H\bigl(\mathcal S,\bigoplus\nolimits_{I_*}(\mathcal C')\bigr)	\ge \min \big\{ r,k-a+\lceil (t-a)/2\rceil\big\}\log_2 M-O_{k,t}(1);$
\vspace{4pt}
\item[(iv)]
$H(\mathbf Y)\ge k\log_2M-O_{k,t}(1)$  for $k< r\le t;$	 
\vspace{4pt}
\item[(v)]
$H(\mathbf Z)\ge \bigl(k+\lceil t/2\rceil\bigr)\log_2M-O_{k,t}(1)$ for $k+\lceil t/2\rceil< r\le t$.
\end{enumerate}	
\end{lemma}

The proof of Lemma~\ref{lem:ub-entropy} is deferred to 
Appendix~\ref{app:pacc-binary-entropy}.

\subsection{Coordinate-wise upper bounds}
In this section, we derive four types of coordinate-wise upper bounds for the rate of binary PACCs using the preceding entropy-based properties. 
For each $i\in[n]$, denote the \emph{$i$th coordinate density} of code $\mathcal C$ by
$$\omega_i\triangleq \frac{|\{\mathbf c\in\mathcal C:\mathbf c(i)=1\}|}{|\mathcal C|}.$$
We first provide the following information-theoretic bounds for frameproof and cover-free codes, whose proof is provided in Appendix~\ref{app:pacc-binary-entropy}.

\begin{lemma}\label{lem:up-fpc-disjunct}
Let $\mathcal C$ be an $(n,M,2)$ code. 
\begin{itemize}
\item If $\mathcal C$ is $t$-frameproof, then
 $\log_2 M \leq \sum_{i=1}^{n}h_2(\omega_i)/t+O_t(\sqrt n+1)$.
 \vspace{2pt}
\item If $\mathcal C$ is $t$-cover-free, then
 $\log_2 M \leq \sum_{i=1}^{n}[h_2(\omega_i/t)-\omega_i h_2(1/t)]+O_t(\sqrt n+1)$.
\end{itemize}
\end{lemma}

Next, we establish four families of coordinate-wise upper bounds for binary PACCs as below.

\begin{proposition}\label{prop:upper-desc}
Let $\mathcal C$ be a binary $(k,t)$-PACC  of length $n$ and size $M\ge t$, and
\begin{align*}
 \mathcal F_{k,t}^{\mathrm{ub}}\triangleq \{\operatorname{Desc}_r:1\leq r\leq t\}
 \cup\{\operatorname{Xor}_a:0\leq a<k\} \cup\{\operatorname{DX}_{a,r}:0\leq a<k,\ 1\leq r\leq t-a\} \cup\{\operatorname{FC}_a:0\leq a\leq k-2\},
\end{align*}
where the functions $\operatorname{Desc}_r,\operatorname{Xor}_a,\operatorname{DX}_{a,r},\operatorname{FC}_a$ are defined in (i)-(iv) below.
Then for every $F\in\mathcal F_{k,t}^{\mathrm{ub}}$, as $n,M\to \infty$,
$$\frac{\log_2 M}{n}\le\frac{1}{n}\sum_{i=1}^n F(\omega_i)+o(1).$$ 

\begin{enumerate}
\item[(i)] 
For $1\le r\le t$, the descendant functions are
\begin{align*}
\operatorname{Desc}_r(p)\triangleq
	\begin{cases}
	\frac{1}{r}h_3\bigl((1-p)^r,p^r, 1-(1-p)^r-p^r\bigr), & r\le k,\\[1ex]
	\frac{1}{k}h_2\bigl((1-p)^r+p^r\bigr), & k<r\le t.
	\end{cases}
\end{align*}
\item[(ii)] For $0\le a<k$,  the modulo-two-sum functions are
\begin{align*}\label{eq:paccub:xor-fun}
\mathsf{Xor}_a(p)\triangleq
\begin{cases}
\displaystyle\frac{h_2\bigl((1-(1-2p)^{\lceil t/2\rceil})/2\bigr)}{\lceil t/2\rceil},
&a=0,\\[8pt]
\displaystyle\frac{p^a+(1-p)^a}{\lceil(t-a)/2\rceil} h_2\!\left(\frac{1-(1-2p)^{\lceil(t-a)/2\rceil}}2\right), &1\le a<k.
\end{cases}
\end{align*}

\item[(iii)] 
For $0\le a<k$ and $1\le r\le t-a$, the descendant and modulo-two-sum functions  are
\begin{align*}\label{eq:paccub:dx-fun}
\operatorname{DX}_{a,r}(p)\triangleq
\begin{cases}
\displaystyle \frac{h_4\bigl((1-p)^r,p^r,b_{r,0}(p),b_{r,1}(p)\bigr)}{r},	& a=0,\ r\le k+\lceil t/2\rceil,\\[8pt]
\displaystyle \frac{h_3\bigl((1-p)^r+p^r,b_{r,0}(p),b_{r,1}(p)\bigr)}{k+\lceil t/2\rceil}, & a=0,\ r>k+\lceil t/2\rceil,\\[8pt]
\displaystyle \frac{(1-p)^a\operatorname{ORX}_r(p)+p^a\operatorname{ORX}_r(1-p)}{\min\{r,k-a+\lceil (t-a)/2\rceil\}},	& 1\le a<k.
\end{cases}
\end{align*}
Here, $b_{r,1}(p)=\tfrac{1-(1-2p)^r-(1-(-1)^r)p^r}{2}$ and $b_{r,0}(p)=1-(1-p)^r-p^r-b_{r,1}(p)$. 
Moreover,
$$\operatorname{ORX}_r(p)\triangleq	h_3\left((1-p)^r,\,	\frac{1-(1-2p)^r}{2},\,	\frac{1+(1-2p)^r}{2}-(1-p)^r\right).$$

\item[(iv)] 
 For $2\le k\le t$ and $0\le a\le k-2$, let $s=k-a-1$. The frameproof and cover-free functions are
\begin{align*}\label{eq:paccub:priv-fun}
\operatorname{FC}_a(p)\triangleq
\begin{cases}
\dfrac{h_2(p)}{k-1}, & a=0,\\[6pt]
\displaystyle (1-p)^a h_2\left(\frac{p}{s}\right)+p^a h_2\left(\frac{1-p}{s}\right)
-\left[p(1-p)^a+(1-p)p^a\right] h_2\left(\frac{1}{s}\right), & 1\le a\le k-2.
\end{cases}
\end{align*}
\end{enumerate}
\end{proposition}
\begin{proof}
We first establish the coordinate probability estimates used throughout the proof. Let $\mathcal C_0\subseteq\mathcal C$ with $|\mathcal C_0|=a<k$, and choose an $r$-subcode $\{\mathbf c_1,\ldots,\mathbf c_r\}$ uniformly from $\mathcal C\setminus\mathcal C_0$, where $1\le r\le t-a$.

We instead consider choosing $r$ codewords independently and uniformly from $\mathcal C$. Conditioned on all chosen codewords being distinct and outside $\mathcal C_0$, their set has the same distribution as $\{\mathbf c_1,\ldots,\mathbf c_r\}$.
The probability that this condition fails is at most $(ra+\binom r2)/M=O_{k,t}(M^{-1})$. 
For each $i\in[n]$ and $\ell\in\{0,\ldots,r\}$, the probability that exactly $\ell$ of the independently chosen codewords have symbol $1$ at coordinate $i$ is $\binom r\ell\omega_i^\ell(1-\omega_i)^{r-\ell}$. Consequently,
$$\Pr\bigl[|\{j\in[r]:\mathbf c_j(i)=1\}|=\ell\bigr]=\binom r\ell\omega_i^\ell(1-\omega_i)^{r-\ell}+O_{k,t}(M^{-1}).$$
When $1\le a<k$, suppose instead that $\mathcal C_0$ is chosen uniformly from the $a$-subcodes of $\mathcal C$. By direct counting, $\Pr[\mathcal C_0(i)=\{0\}] =(1-\omega_i)^a+O_k(M^{-1})$ and $\Pr[\mathcal C_0(i)=\{1\}] =\omega_i^a+O_k(M^{-1})$.

We first prove (i). For $1\le r\le k$, choose an $r$-subcode $\mathcal C'$ uniformly from $\mathcal C$, and let $\mathcal S=\operatorname{desc}(\mathcal C')$. 
By Lemma~\ref{lem:ub-entropy}(i),	$H(\mathcal S)\ge r\log_2 M-O_{k,t}(1)$. 
For each $i\in[n]$, the probabilities that $\mathcal S(i)$ equals $\{0\}$, $\{1\}$, or $\{0,1\}$ are $(1-\omega_i)^r$, $\omega_i^r$, and $1-(1-\omega_i)^r-\omega_i^r$, respectively, up to $O_{k,t}(M^{-1})$.	By entropy continuity, $H(\mathcal S(i))\le h_3((1-\omega_i)^r,\omega_i^r,1-(1-\omega_i)^r-\omega_i^r)+O_{k,t}(\log_2 M/M)$. 
Using entropy subadditivity $H(\mathcal S)\le\sum_{i=1}^n H(\mathcal S(i))$, we obtain $$r\log_2 M\le \sum_{i=1}^n h_3\bigl((1-\omega_i)^r,\omega_i^r,	1-(1-\omega_i)^r-\omega_i^r\bigr)+O_{k,t}\!\left(1+\frac{n\log_2 M}{M}\right).$$
Dividing by $rn$ and letting $n,M\to\infty$ gives the first case of $\operatorname{Desc}_r$. 
	
For $r>k$, consider $\mathbf Y$ defined in Lemma~\ref{lem:ub-entropy}(iv). 
By the coordinate probability estimate above, $\Pr[\mathbf Y_i=0]=(1-\omega_i)^r+\omega_i^r+O_{k,t}(M^{-1}).$
Since $H(\mathbf Y)\ge k\log_2 M-O_{k,t}(1)$ by Lemma~\ref{lem:ub-entropy}(iv)
entropy continuity and subadditivity gives
$$k\log_2 M\le \sum_{i=1}^n h_2\bigl((1-\omega_i)^r+\omega_i^r\bigr) +O_{k,t}\left(1+\frac{n\log_2 M}{M}\right).$$
Dividing by $kn$ proves the second case of (i).

Next, we prove (ii). Let $\mathcal C_0\subseteq \mathcal C$ with $|\mathcal C_0|=a<k$, and let $r=\lceil(t-a)/2\rceil$.
Choose an $r$-subcode $\mathcal C'=\{\mathbf c_1,\ldots,\mathbf c_r\}$ uniformly from $\mathcal C\setminus\mathcal C_0$. By Lemma~\ref{lem:ub-entropy}(ii), $H(\bigoplus\nolimits_{I_*}(\mathcal C'))=\log_2\binom{M-a}{r}=r\log_2M-O_{k,t}(1)$. 
For each $i\in I_*$, $\left(\bigoplus\nolimits_{I_*}(\mathcal C')\right)(i)=1$ if and only if the number of $1$'s among $\mathbf c_1(i),\ldots,\mathbf c_r(i)$ is odd.
Thus $$\Pr\Big[\Big(\bigoplus\nolimits_{I_*}(\mathcal C')\Big)(i)=1\Big]=\sum_{\substack{0\le \ell\le r \\ \ell \text{ is odd} }}\binom{r}{\ell}\omega_i^{\ell}(1-\omega_i)^{r-\ell} + O_{k,t}(M^{-1})=\frac{1-(1-2\omega_i)^r}{2} + O_{k,t}(M^{-1}).$$
Entropy continuity and subadditivity therefore yield
$$r\log_2M\le\sum_{i\in I_*} h_2\!\left(\frac{1-(1-2\omega_i)^r}{2}\right)+O_{k,t}\!\left(1+\frac{n\log_2 M}{M}\right).$$
For $a=0$, we have $I_*=[n]$ and $r=\lceil t/2\rceil$,  which gives $\operatorname{Xor}_0$ by dividing by $rn$.
For $1\le a<k$, take expectations over a uniformly random $a$-subcode $\mathcal C_0$.
Since $i\in I_*$ if and only if	$\mathcal C_0(i)=\{0\}$ or $\{1\}$,
$$\Pr[i\in I_*]=(1-\omega_i)^a+\omega_i^a+O_k(M^{-1}).$$
Substituting this estimate into the preceding inequality and dividing by $rn$ gives	$\operatorname{Xor}_a$, completing (ii).

For (iii), first consider $a=0$, so that $I_*=[n]$. 
Choose an $r$-subcode $\mathcal C'$ uniformly from $\binom{\mathcal C}{r}$, and let $\mathcal S=\operatorname{desc}(\mathcal C')$. 
For each $i\in[n]$, the pair $\bigl(\mathcal S(i),(\bigoplus\nolimits_{I_*}(\mathcal C'))(i)\bigr)$ has four possible states:  $(\{0\},0)$, $(\{1\},r\bmod 2)$, $(\{0,1\},0)$ and $(\{0,1\},1)$. 
The first two correspond to all symbols in $\mathcal C'(i)$ being zero and one, respectively, while the last two correspond to both symbols being present with an even and odd number of ones, respectively.
These four states have probabilities $(1-\omega_i)^r,\,\omega_i^r,\,b_{r,0}(\omega_i),\,b_{r,1}(\omega_i)$, respectively, up to $O_{k,t}(M^{-1})$.
By continuity of entropy, 
$$H\bigl(\mathcal S(i),(\bigoplus\nolimits_{I_*}(\mathcal C'))(i)\bigr)\le h_4\bigl((1-\omega_i)^r,\omega_i^r,	b_{r,0}(\omega_i), b_{r,1}(\omega_i)\bigr)	+O_{k,t}\!\left(\frac{\log_2 M}{M}\right).$$
If $r\le k+\lceil t/2\rceil$, Lemma~\ref{lem:ub-entropy}(iii) gives $H\bigl(\mathcal S,\bigoplus\nolimits_{I_*}(\mathcal C')\bigr) \ge r\log_2M-O_{k,t}(1)$.
Together with entropy subadditivity, this yields
$$r\log_2 M\le \sum_{i=1}^n h_4\bigl((1-\omega_i)^r,\omega_i^r, b_{r,0} (\omega_i),b_{r,1}(\omega_i)\bigr)+O_{k,t}\left(1+\frac{n\log_2 M}{M}\right).$$
If $r> k+\lceil t/2\rceil$, consider $\mathbf Z$ defined in Lemma~\ref{lem:ub-entropy}(v).
For each $i\in[n]$, $Z_i$ merges the first two states above into $\star$, while retaining the last two states. 
Thus, the probabilities of $Z_i=\star$, $0$, and $1$ are $(1-\omega_i)^r+\omega_i^r,\,b_{r,0}(\omega_i),\,b_{r,1}(\omega_i)$, respectively, up to $O_{k,t}(M^{-1})$. 
By Lemma~\ref{lem:ub-entropy}(v), entropy continuity, and subadditivity, we obtain
\begin{align*}
\left(k+\left\lceil t/2\right\rceil\right)\log_2 M \le \sum_{i=1}^n
h_3\bigl((1-\omega_i)^r+\omega_i^r,b_{r,0}(\omega_i),b_{r,1}(\omega_i)\bigr) +O_{k,t}\left(1+\frac{n\log_2 M}{M}\right).
\end{align*}
Dividing these inequalities by their respective coefficients of $\log_2 M$
and by $n$ proves the cases with $a=0$.

It remains to consider $1\le a<k$. For a fixed $a$-subcode $\mathcal C_0\subseteq\mathcal C$, choose an $r$-subcode $\mathcal C'$ uniformly from  $\mathcal C\setminus \mathcal C_0$, 
and let  $\mathcal S=\operatorname{desc}(\mathcal C_0\cup \mathcal C')$.
For $i\notin I_*$, $\mathcal S(i)=\{0,1\}$ and the modulo-two sum is restricted to $I_*$, so these coordinates do not contribute to the joint entropy $H\bigl(\mathcal S(i),(\bigoplus\nolimits_{I_*}(\mathcal C'))(i)\bigr)$.

For $i\in I_*$ with $\mathcal C_0(i)=\{0\}$,
the pair $\bigl(\mathcal S(i),(\bigoplus\nolimits_{I_*}(\mathcal C'))(i)\bigr)$ takes values among $(\{0\},0)$, $(\{0,1\},1)$, and $(\{0,1\},0)$.
These correspond, respectively, to all $r$ symbols being $0$s, an odd number of $1$s, and a positive even number of $1$s at coordinate $i$. 
Their probabilities are $(1-\omega_i)^r,\, \frac{1-(1-2\omega_i)^r}{2}$, and $\frac{1+(1-2\omega_i)^r}{2}-(1-\omega_i)^r $, respectively, up to $O_{k,t}(M^{-1})$. 
 Using entropy continuity, $H\bigl(\mathcal S(i),(\bigoplus\nolimits_{I_*}(\mathcal C'))(i)\bigr)\le \operatorname{ORX}_r(\omega_i)+O_{k,t}\!\left(\frac{\log_2 M}{M}\right)$. 
Similarly, for $i\in I_*$ with $\mathcal C_0(i)=\{1\}$, 
interchanging zeros and ones only relabels the modulo-two-sum values, so the same argument gives $H\bigl(\mathcal S(i),(\bigoplus\nolimits_{I_*}(\mathcal C'))(i)\bigr)\le \operatorname{ORX}_r(1-\omega_i)+O_{k,t}\!\left(\frac{\log_2 M}{M}\right)$.

For each fixed $\mathcal C_0$, entropy subadditivity gives 
$H\bigl(\mathcal S, \bigoplus\nolimits_{I_*}(\mathcal C')\bigr)\le
\sum_{i\in I_*} H\bigl(\mathcal S(i),(\bigoplus\nolimits_{I_*}(\mathcal C'))(i)\bigr).$ By Lemma~\ref{lem:ub-entropy}(iii), the left-hand side is at least
$\min\{r,k-a+\lceil(t-a)/2\rceil\} \log_2 M-O_{k,t}(1)$.
Taking expectation over a uniformly random $a$-subcode $\mathcal C_0$, and 
using $\Pr[\mathcal C_0(i)=\{0\}]=(1-\omega_i)^a+O_k(M^{-1})$ and $\Pr[\mathcal C_0(i)=\{1\}]=\omega_i^a+O_k(M^{-1})$, 
we have
\begin{align*}
\min\{r,k-a+\lceil(t-a)/2\rceil\}\log_2 M
\le \sum_{i=1}^n\bigl[ (1-\omega_i)^a\operatorname{ORX}_r(\omega_i) +\omega_i^a\operatorname{ORX}_r(1-\omega_i) \bigr]
 +O_{k,t}\!\left(1+\frac{n\log_2 M}{M}\right).
\end{align*}
Dividing by $n\min\{r,k-a+\lceil(t-a)/2\rceil\}$ proves the remaining case of (iii).

Finally, we prove (iv), where $k\ge2$. For $a=0$, Proposition~\ref{propo-PACC-relation}(ii) implies that $\mathcal C$ is $\bar k$-separable and hence $(k-1)$-frameproof~\cite{Cheng-Miao,Blackburn-15}. Applying Lemma~\ref{lem:up-fpc-disjunct} 
gives
$$\log_2 M \le \sum_{i=1}^n\frac{h_2(\omega_i)}{k-1} +O_k(\sqrt n+1),$$
which proves the case $a=0$ after dividing by $n$.

For $1\le a\le k-2$, fix an $a$-subcode $\mathcal C_0\subseteq\mathcal C$. Project  the codewords in $\mathcal C\setminus\mathcal C_0$ onto $I_*$ and complement each retained coordinate at which $\mathcal C_0(i)=\{1\}$. Denote the resulting code by $\mathcal D_{\mathcal C_0}$. By Lemma~\ref{lem:common-subcode-xor}(iii), $\mathcal D_{\mathcal C_0}$ is an $s$-cover-free code of size $M-a$, where $s=k-a-1$.

For each $i\in I_*$,  let $\omega_i'$ denote the density of ones in $\mathcal D_{\mathcal C_0}$. Then $\omega_i'=M\omega_i/(M-a)$ if $\mathcal C_0(i)=\{0\}$, and $\omega_i'=M(1-\omega_i)/(M-a)$	if $\mathcal C_0(i)=\{1\}$.
Applying Lemma~\ref{lem:up-fpc-disjunct} to $\mathcal D_{\mathcal C_0}$ gives
\begin{align*}\label{eq:disjuc-k-a-1}
\log_2(M-a)\le\sum_{i\in I_*}\left[h_2\left(\frac{\omega_i'}s\right)
-\omega_i' h_2\left(\frac1s\right)\right]+O_k(\sqrt n+1).
\end{align*}
Since $a$ is fixed,	$\omega_i'=\omega_i+O_k(M^{-1})$ when $\mathcal C_0(i)=\{0\}$, and	$\omega_i'=1-\omega_i+O_k(M^{-1})$	when $\mathcal C_0(i)=\{1\}$.
By entropy continuity, replacing $\omega_i'$ by $\omega_i$ or $1-\omega_i$,
respectively, incurs an error of $O_k(\log_2 M/M)$ per coordinate.

Take expectations over a uniformly chosen $a$-subcode $\mathcal C_0$, and 
using  $\Pr[\mathcal C_0(i)=\{0\}]=(1-\omega_i)^a+O_k(M^{-1})$ and $\Pr[\mathcal C_0(i)=\{1\}]=\omega_i^a+O_k(M^{-1})$ for each $i\in[n]$, we have
\begin{align*}
\mathbb E_{\mathcal C_0}\left[\sum_{i\in I_*}\left(h_2\left(\frac{\omega_i'}s\right)-\omega_i'h_2\left(\frac1s\right)\right)\right]=\sum_{i=1}^n\operatorname{FC}_a(\omega_i)+O_k\left(\frac{n\log_2 M}{M}\right).
\end{align*}
Consequently, $$\log_2(M-a) \leq\sum_{i=1}^{n}\operatorname{FC}_a(\omega_i)       +O_k\!\left(\sqrt n+1+\frac{n\log_2M}{M}\right).$$
Since $\log_2(M-a)=\log_2M+O_k(M^{-1})$, dividing by $n$ proves the second case of (iv). 
\end{proof}

\subsection{Combined upper bound and numerical results for binary PACCs}
We now combine the coordinate-wise bounds in Proposition~\ref{prop:upper-desc} to obtain our final upper bound for binary PACCs.

\begin{theorem}\label{thm:ub-pacc-combined}
 Let $t\geq2$ and $1\leq k\leq t$. With $\mathcal F_{k,t}^{\mathrm{ub}}$ defined
in Proposition~\ref{prop:upper-desc}, we have
\begin{align*}\label{eq:pacc-combined-bound}
 R_{\mathrm{PACC}}(k,t) \leq \min_{\substack{ F\in\mathcal F_{k,t}^{\mathrm{ub}}\\  \gamma_F\geq0,\ \sum_{F}\gamma_F=1}} \ \max_{0\leq p\leq1/2}
 \sum_{F\in\mathcal F_{k,t}^{\mathrm{ub}}}\gamma_F F(p).
\end{align*}
\end{theorem}
\begin{proof}
Let $\mathcal C$ be a binary $(k,t)$-PACC  of length $n$ and size $M$.
By Proposition~\ref{prop:upper-desc}, every $F\in\mathcal F_{k,t}^{\mathrm{ub}}$ satisfies $\frac{\log_2M}{n} \leq\frac{1}{n}\sum_{i=1}^{n}F(\omega_i)+o(1).$
Choose nonnegative weights $\gamma_F$, $F\in\mathcal F_{k,t}^{\mathrm{ub}}$, satisfying  $\sum_{F}\gamma_F=1$. Multiplying these inequalities by their respective weights $\gamma_F$ and summing over $F$ gives
\begin{align*}
\frac{\log_2 M}{n}\le \frac1n\sum_{i=1}^n\sum_{F\in\mathcal F_{k,t}^{\mathrm{ub}}}
\gamma_F F(\omega_i)+o(1)
\le \max_{0\le p\le1/2}\sum_{F\in\mathcal F_{k,t}^{\mathrm{ub}}}\gamma_F F(p)+o(1).
\end{align*}
Here, the second inequality follows since each $\omega_i\in[0,1]$ and $F(p)=F(1-p)$ for every $F\in\mathcal F_{k,t}^{\mathrm{ub}}$.
Since the inequality holds for any weights $\gamma_F$, taking the limit superior and then minimizing over $\gamma_F$ proves the theorem.
\end{proof}

 \begin{table}[ht] \small 
 \caption{Numerical upper bounds from Theorem~\ref{thm:ub-pacc-combined} for binary $(k,t)$-PACCs, $3\leq t\leq12$.}
 \label{tab:pacc-binary-upper}
 \centering
 \setlength{\tabcolsep}{3.8pt}
 \begin{tabular}{c|cccccccccc}
	\hline
	\diagbox[width=1.8cm,height=0.5cm]{$k$}{$t$} & 3 & 4 & 5 & 6 & 7 & 8 & 9 & 10 & 11 & 12 \\
	\hline
$t$-MIPPC~\cite{Yang-Gu-Zhang-23ISIT}& 0.50000 & 0.50000 & 0.33334 & 0.33334 & 0.25000 & 0.25000 & 0.20000 & 0.20000 & 0.16667 & 0.16667 \\  
\hline 
1&0.50000&\textbf{0.49646} &\textbf{0.33333} &\textbf{0.33305} &\textbf{0.24999} &\textbf{0.24991} &\textbf{0.19999} &\textbf{0.19996} &\textbf{0.16666} &\textbf{0.16664} \\
 2&0.48548 &0.39108 &0.30564 &0.30422 &0.24775 &0.24632 &0.19941 &0.19893 &0.16641 &0.16621 \\
 3 & 0.36352 &0.33238 &0.30151 &0.25417 &0.21803 &0.21780 &0.18106 &0.18106 &0.15114 &0.15114\\
 4 &-- &\textbf{0.24621} & 0.23350 &0.22398 &0.21191 &0.19090 &0.16981 &0.15954 &0.15114 &0.13570 \\
 5 &-- &-- &\textbf{0.16617} &0.15937 &0.15373 &0.14864 &0.14400 &0.13977 &0.13167 &0.12806 \\
 6 &-- &-- &-- &\textbf{0.11273} &0.11273 &0.11259 &0.10919 &0.10603 &0.10313 &0.10054 \\
 7 &-- &-- &-- &-- &\textbf{0.08238} &0.08238 &0.08236 &0.08203 &0.08137 &0.08052 \\
 8&--&--&--&--&--&\textbf{0.06489} &0.06489 &0.06489 &0.06463 &0.06415 \\
 9&--&--&--&--&--&--&\textbf{0.05281} &0.05281 &0.05281 &0.05281 \\
 10&--&--&--&--&--&--&--&\textbf{0.04385} &0.04385 &0.04385 \\
 11&--&--&--&--&--&--&--&--&\textbf{0.03737} &0.03737 \\
 12&--&--&--&--&--&--&--&--&--&\textbf{0.03238} \\ \hline
$\bar t$-SC~\cite{Dyachkov2019Separable,Vorobev2022Separating} & 0.36352 & 0.25188 & 0.19929 & 0.14046 & 0.10565 & 0.08300 & 0.06731 & 0.05591 & 0.04733 & 0.04068 \\ \hline 
 \end{tabular}
\end{table}

Table~\ref{tab:pacc-binary-upper} lists numerical upper bounds for binary $(k,t)$-PACCs obtained from Theorem~\ref{thm:ub-pacc-combined} for $3\leq t\leq12$ and $1\le k\le t$.
For comparison, we include existing upper bounds for binary $t$-MIPPCs~\cite{Yang-Gu-Zhang-23ISIT} and $\bar t$-separable codes~\cite{Dyachkov2019Separable,Vorobev2022Separating}, which correspond to $(k,t)$-PACCs with $k=1$ and $k=t$, respectively.
When $t=3,4$, the known upper bounds for $\bar t$-separable codes are obtained from the entropy bound in \cite{Dyachkov2019Separable}; when $5\le t\le12$, they are obtained from the fact that a binary $\bar t$-separable code is $(t-1)$-frameproof~\cite{Blackburn-15} and hence yields a $(t-2)$-cover-free code with one fewer codeword~\cite{Zhao-Zhang24}, together with the bounds for cover-free codes in \cite{Vorobev2022Separating}.
The corresponding boldface entries in Table~\ref{tab:pacc-binary-upper} show that the bounds newly obtained in Theorem~\ref{thm:ub-pacc-combined} improve upon the best-known bounds for both $t$-MIPPCs and $\bar t$-separable codes when $4\le t\le12$.
These improvements result from suitable weighted combinations of the coordinate-wise bounds. Beyond these improvements for $k=1$ and $k=t$, Table~\ref{tab:pacc-binary-upper} fills the gap by providing upper bounds for all intermediate values $1<k<t$.

\section{Lower and upper bounds for $q$-ary PACCs} 
\label{Sec:bounds:q-ary-PACC}
In this section, we study the asymptotic rate of $q$-ary $(k,t)$-PACCs for fixed length $n$ as $q\to\infty$. We establish lower bounds on the largest possible asymptotic code rate using the probabilistic method and derive upper bounds through connections to related code classes. These bounds coincide and give the optimal asymptotic rates in certain regimes.
	
\subsection{Lower bounds for  $q$-ary  PACCs} \label{subsec:lower-bounds:q-ary-PACC}	
We derive lower bounds for $q$-ary PACCs by random coding.
The following lemma gives sufficient conditions for $(k,t)$-PACCs in terms of the coordinate  projections of subcodes.
	
\begin{lemma}\label{lem:qary-small-k}
Let $t\ge2$ be an integer and $\mathcal C\subseteq Q^n$ be a code.
\begin{enumerate}
\item If every even-cardinality subcode $\mathcal V\subseteq\mathcal C$	with $2\le |\mathcal V|\le 2t$ satisfies
	\begin{equation}\label{eq:k2-projection-condition}
	\sum_{i=1}^n |\mathcal V(i)| > \frac{n|\mathcal V|}{2},			
	\end{equation}
then $\mathcal C$ is a $(2,t)$-PACC.
			
\item Let $3\le k\le t$ and $s_{k,t}=t+\lceil\frac{t-1}{k-2}\rceil$. 
If every subcode $\mathcal V\subseteq\mathcal C$ with $2\le |\mathcal V|\le s_{k,t}$ satisfies
	\begin{equation}\label{eq:k3-projection-condition}
	\sum_{i=1}^n(|\mathcal{V}|-|\mathcal{V}(i)|)< \frac{n(|\mathcal V|-1)}{k-1},		
	\end{equation}
then $\mathcal C$ is a $(k,t)$-PACC. 
\end{enumerate}
\end{lemma}
\begin{proof}
By Proposition~\ref{pro:forbidden-pacc}, it suffices to exclude forbidden $(k,t)$-configurations under the respective hypotheses.
Suppose, to the contrary, that $\mathcal R=\{\mathcal R_1,\ldots,\mathcal R_m\}$	is such a configuration. 
Let	$\mathcal U=\bigcup_{\ell=1}^{m}\mathcal R_\ell$, $\mathcal I=\bigcap_{\ell=1}^{m}\mathcal R_\ell$,	$s=|\mathcal U|$, and $a=|\mathcal I|$.
Since $\mathcal R$ is forbidden, we have $s\ge2$, $a\le k-1$, and $\mathcal I\subsetneq\mathcal U$.
Moreover, $\mathcal U(i)=\mathcal R_\ell(i)$ for every $i\in[n]$ and $\ell\in[m]$, so $|\mathcal U(i)|\le t$.
		
Fix $i\in[n]$ and $\mathcal W\subseteq\mathcal U\setminus\mathcal I$. For each $\alpha\in\mathcal W(i)$, choose $\mathbf c\in\mathcal W$	with $\mathbf c(i)=\alpha$.
Since $\mathbf c\notin\mathcal I$, some $\mathcal R_\ell$ does not contain $\mathbf c$.
However, $\alpha\in\mathcal U(i)=\mathcal R_\ell(i)$, so there exists $\mathbf c'\in\mathcal R_\ell$ with $\mathbf c'(i)=\alpha$,
and necessarily $\mathbf c'\ne\mathbf c$.
Thus, for each $\alpha\in\mathcal W(i)$, at least two distinct codewords $\mathbf c,\mathbf c'\in\mathcal U$ satisfy $\mathbf c(i)=\mathbf c'(i)=\alpha$,
whereas for each $\alpha\in\mathcal U(i)\setminus\mathcal W(i)$, at least one codeword $\mathbf c\in\mathcal U$ satisfies 	$\mathbf c(i)=\alpha$.
Counting the $s$ codewords of $\mathcal U$ according to their $i$th coordinate values gives
		\begin{equation}\label{eq:q-lem-joint-projection}
			s \ge 2|\mathcal W(i)|	+|\mathcal U(i)\setminus\mathcal W(i)|  =|\mathcal U(i)|+|\mathcal W(i)|.
		\end{equation}

\textbf{1).}
Let $k=2$ and assume~\eqref{eq:k2-projection-condition}.
If $s\ge2t$, any subcode $\mathcal V\subseteq \mathcal U$ of size $2t$ satisfies $\sum_{i=1}^{n}|\mathcal V(i)|\le nt =n|\mathcal V|/2$, contradicting~\eqref{eq:k2-projection-condition}. Thus $2\le s\le2t-1$.
		
If $s$ is even, take $\mathcal V=\mathcal U$ and let $\mathcal W=\mathcal U\setminus\mathcal I$.
Since $a\le1$, we have $|\mathcal W(i)|\ge|\mathcal U(i)|-1$ for every $i\in[n]$.
Together with~\eqref{eq:q-lem-joint-projection}, this gives $2|\mathcal V(i)|\le s+1$, and thus $|\mathcal V(i)|\le s/2$ by integrality.
		
If $s$ is odd, choose $\mathcal V\subseteq\mathcal U\setminus\mathcal I$ with $|\mathcal V|=s-1$, which is possible since $a\le1$.
Applying~\eqref{eq:q-lem-joint-projection} with $\mathcal W=\mathcal V$ and using $\mathcal V(i)\subseteq\mathcal U(i)$, we obtain $2|\mathcal V(i)|\le s$. Thus $|\mathcal V(i)|\le(s-1)/2$ for every $i\in[n]$.
		
In either case, $\mathcal V$ has even cardinality with $2\le|\mathcal V|\le2t$ and satisfies $\sum_{i=1}^{n}|\mathcal V(i)|\le n|\mathcal V|/2$, contradicting~\eqref{eq:k2-projection-condition}. This proves 1).
		
\textbf{2).}
Let $3\le k\le t$ and assume~\eqref{eq:k3-projection-condition}.
If $s\ge s_{k,t}$, choose $\mathcal{V}\subseteq \mathcal{U}$ such that $|\mathcal{V}|=s_{k,t}$. Since $|\mathcal{V}(i)|\le |\mathcal{U}(i)|\le t$ for each $i\in[n]$, we have
$$\sum_{i=1}^n(|\mathcal{V}|-|\mathcal{V}(i)|)\ge n(s_{k,t}-t)\ge \frac{n(s_{k,t}-1)}{k-1},$$
where the second inequality follows from $(k-2)(s_{k,t}-t)\ge t-1$. This contradicts~\eqref{eq:k3-projection-condition}.

It remains to consider $2\le s<s_{k,t}$. Let $\mathcal W=\mathcal U\setminus\mathcal I$ and $v=|\mathcal W|=s-a\ge1$.
Summing~\eqref{eq:q-lem-joint-projection} over $i\in[n]$ and using~\eqref{eq:k3-projection-condition}, we obtain
\begin{align*}
nv\le \sum_{i=1}^{n}  \bigl[(s-|\mathcal U(i)|)+(v-|\mathcal W(i)|)\bigr] < \frac{n\bigl[(s-1)+(v-1)\bigr]}{k-1}\le nv,
\end{align*}
which is a contradiction.
The strict inequality follows by applying~\eqref{eq:k3-projection-condition} to $\mathcal U$ and, when $v\ge2$, to $\mathcal W$; when $v=1$, we have $\sum_{i=1}^{n}(v-|\mathcal W(i)|)=0$.
The last inequality follows from $(s-1)+(v-1)=a+2(v-1) \le (k-1)+(k-1)(v-1)=(k-1)v,$ since $a\le k-1$ and $k\ge3$.
This proves 2) and completes the proof. 
\end{proof}

We now use Lemma~\ref{lem:qary-small-k} to obtain the following lower bounds for $(k,t)$-PACCs. 
\begin{theorem}\label{thm:qary-PACC-lower}
	Let $n\ge2$ and $t\ge2$ be fixed integers. Then, for $1\le k\le t$,
		\begin{equation}\label{eq:qary-pacc-lower}
			R_{\mathrm{PACC}}(k,t,n)\ge
			\begin{cases}
				\dfrac{t}{2t-1}, & k=1,2,\\[8pt]
				\dfrac{1}{k-1}, & 3\le k\le t.
			\end{cases}
		\end{equation}
\end{theorem}
	
\begin{proof}
For $2\le k\le t$, let $R$ denote the corresponding right-hand side of~\eqref{eq:qary-pacc-lower}, and set	$M=\lfloor\varepsilon q^{nR}\rfloor$, where $\varepsilon>0$ is independent of $q$ and will be chosen sufficiently small.
Choose words $\mathbf c_1,\ldots,\mathbf c_M$ independently and uniformly at random from $Q^n$, and let $\mathcal{C}=(\mathbf c_1,\ldots,\mathbf c_M)$.
For each nonempty subset $J\subseteq[M]$, write $\mathcal C_J=\{\mathbf c_j:j\in J\}$.
				
We first establish a probability  bound. 
Fix an $s$-subset $J\subseteq[M]$, where $s$ is independent of $q$.
For a fixed coordinate $i\in[n]$ and an integer $1\le d_i\le s$, the event $|\mathcal C_J(i)|=d_i$ requires the $s$ entries $\mathbf c_j(i)$, $j\in J$, to take exactly $d_i$ distinct values.
There are $\binom{q}{d_i}$ choices for these values and at most	$d_i^s$ assignments of them to the $s$ entries. Thus $\Pr[|\mathcal C_J(i)|=d_i]\le\binom{q}{d_i}d_i^s/q^s$.
		
For any fixed $d$, summing over all integer tuples	$(d_1,\ldots,d_n)$ with $1\le d_i\le s$ and	$\sum_{i=1}^{n}d_i\le d$, and using independence of the coordinates, we obtain
	\begin{equation}\label{eq:qary-projection-tail}
			\Pr\left[\sum_{i=1}^{n}|\mathcal C_J(i)|\le d\right] \le 
			\sum_{\substack{1\le d_1,\ldots,d_n\le s,\\	d_1+\cdots+d_n\le d}}\prod_{i=1}^{n}\binom{q}{d_i}\frac{d_i^s}{q^s}
			=O\bigl(q^{d-ns}\bigr), 
	\end{equation}
where the last estimate follows since there are at most $s^n$ admissible tuples, and each summand is $O(q^{d-ns})$, as $\binom{q}{d_i}\le q^{d_i}$ and $\sum_{i=1}^{n}d_i\le d$. We now consider two cases,  $k=2$ and $3\le k\le t$.
		
\emph{\bf Case 1. $k=2$.}
Here $R=t/(2t-1)$.	For $1\le h\le t$, a $2h$-subset $J\subseteq[M]$ is \emph{bad} if $\sum_{i=1}^{n}|\mathcal C_J(i)|\le nh$. Let $Z_2$ be the total number of these bad subsets.
By~\eqref{eq:qary-projection-tail}, a fixed $2h$-subset is bad	with probability at most $\kappa_1q^{-nh}$ for all sufficiently large $q$, where $\kappa_1>0$ depends only on $n$ and $t$.
By linearity of expectation and $M\le\varepsilon q^{nR}$,
	\begin{equation}\label{eq:qary-k2-count}
			\mathbb E [Z_2] \le \kappa_1\sum_{h=1}^{t}\binom{M}{2h}q^{-nh} \le \kappa_1 M\sum_{h=1}^{t} M^{2h-1}q^{-nh}
			\le \kappa_1 M\sum_{h=1}^{t} \varepsilon^{2h-1}q^{n(h-t)/(2t-1)}.
	\end{equation}
Since $h\le t$, every exponent of $q$ is nonpositive.
Choose $\varepsilon>0$ sufficiently small that $\kappa_1\sum_{h=1}^{t}\varepsilon^{2h-1}\le1/2$.
Then $\mathbb E [Z_2]\le M/2$ for all sufficiently large $q$.

\emph{\bf Case 2. $3\le k\le t$.}
Here $R=1/(k-1)$. Let $s_{k,t}=t+\lceil\frac{t-1}{k-2}\rceil$. For $2\le s\le s_{k,t}$, call an $s$-subset $J\subseteq[M]$ \emph{bad} if $\sum_{i=1}^n|\mathcal C_J(i)|\le ns-\frac{n(s-1)}{k-1}$. Let $Z_{k}$ be the total number of these bad subsets.
By~\eqref{eq:qary-projection-tail}, a fixed $s$-subset is bad with probability at most $\kappa_2q^{-n(s-1)/(k-1)}$ for all sufficiently large $q$, where $\kappa_2>0$ depends only on $n,k,t$.
By linearity of expectation and $M\le\varepsilon q^{n/(k-1)}$,
		\begin{equation}\label{eq:qary-k3-count}
			\mathbb E [Z_{k}] \le \kappa_2\sum_{s=2}^{s_{k,t}} \binom{M}{s}q^{-n(s-1)/(k-1)} \le \kappa_2 M\sum_{s=2}^{s_{k,t}} M^{s-1}q^{-n(s-1)/(k-1)}
			\le \kappa_2 M\sum_{s=2}^{s_{k,t}}	\varepsilon^{s-1}.
		\end{equation}
Choose $\varepsilon>0$ sufficiently small that $\kappa_2\sum_{s=2}^{s_{k,t}} \varepsilon^{s-1}\le1/2$.
Then $\mathbb E [Z_{k}]\le M/2$ for all sufficiently large $q$.

In either case, choose a realization for which the corresponding number of bad subsets is at most $M/2$. 
Delete one column indexed by each bad subset whenever all its columns are still present. At most $M/2$ columns are deleted, so at least $M/2$ columns remain, and no bad subset is entirely retained. 
Moreover, the remaining columns are pairwise distinct, since every pair of identical columns forms a bad two-subset in either case.

Let $\mathcal C'$ be the code formed by the remaining columns.
By the definition of bad subsets, $\mathcal C'$ satisfies~\eqref{eq:k2-projection-condition} when $k=2$ and~\eqref{eq:k3-projection-condition} when $3\le k\le t$.
Thus, by Lemma~\ref{lem:qary-small-k}, $\mathcal C'$ is a $(k,t)$-PACC.
Since $|\mathcal C'|\ge M/2$ and $M=\lfloor\varepsilon q^{nR}\rfloor$ with  $\varepsilon>0$, we obtain $R_{\mathrm{PACC}}(k,t,n)\ge R$.
This proves~\eqref{eq:qary-pacc-lower} for $2\le k\le t$. Finally, the case $k=1$ follows from Proposition~\ref{propo-PACC-relation}(i), since every $(2,t)$-PACC is also a $(1,t)$-PACC.
\end{proof}

\subsection{Upper bounds and asymptotic rates for $q$-ary PACCs}
	\label{subsec:upper-bounds:q_ary-PACC}
We establish upper bounds for PACCs by combining the relationships in Proposition~\ref{propo-PACC-relation} with known upper bounds on $q$-ary $t$-MIPPCs and $\bar{k}$-separable	codes. According to the lower bounds in Section~\ref{subsec:lower-bounds:q-ary-PACC}, it yields optimal asymptotic rates for PACCs in certain regimes.
	
\begin{theorem}\label{thm:upper-PACC_q}
Let $n\ge2$ and $t\ge2$ be integers. Then, for $1\le k\le t$,
	\begin{align*}
			R_{\rm PACC}(k,t,n)\le
			\begin{cases}
				\displaystyle \frac12+\delta(t,n),	& k=1,\\[6pt]
				\displaystyle \min\left\{ \frac12+\delta(t,n), \frac{\lceil 2n/3\rceil}{n} \right\},  & k=2,\\[8pt]
				\displaystyle \frac{\lceil n/(k-1)\rceil}{n},  & 3\le k\le t,
			\end{cases}
		\end{align*}
where
	\begin{align*}\label{eq:delta_tn}	     
		\delta(t,n)\triangleq
		\begin{cases}
			\frac{1}{2t} , & \text{if $n$ is even,}\\[2pt]
			\max\{ \frac{n+1}{2tn}, \frac{1}{2n} \}, & \text{if $n$ is odd and $t$ is even,}\\[2pt]
			\max\{ \frac{1}{2t}, \frac{1}{2n} \}, & \text{if $n$ is odd and $t$ is odd.}
		\end{cases}       
	\end{align*}	
\end{theorem}	
\begin{proof}
By parts (i) and (iii) of Proposition~\ref{propo-PACC-relation}, every $(k,t)$-PACC is a $t$-MIPPC. Thus~\cite[Theorem 2.2]{Cheng-F-J-L-Miao}  gives
$$R_{\rm PACC}(k,t,n) \le R_{\rm MIPPC}(t,n) \le \frac12+\delta(t,n).$$
For $k\ge2$, Proposition~\ref{propo-PACC-relation}(ii) further implies that every $(k,t)$-PACC is a $\bar{k}$-separable code.
Applying~\cite[Theorem 3]{Blackburn-15} for $k=2$ and~\cite[Theorem 2.8]{Gao-Ge-14} for $k\ge3$, we obtain
	\begin{align*}
			R_{\rm PACC}(k,t,n)	\le R_{\rm SC}(\bar{k},n) \le
			\begin{cases}
				\lceil2n/3\rceil/n, & k=2,\\
				\lceil n/(k-1)\rceil/n, & k\ge3.
			\end{cases}
	\end{align*}
For $k\ge3$, the separable-code bound satisfies $$\frac{\lceil n/(k-1)\rceil}{n} \le \frac{\lceil n/2\rceil}{n}\le \frac12+\delta(t,n),$$
where the last inequality follows from the definition of $\delta(t,n)$. Combining these bounds proves the theorem.
\end{proof}

Theorems~\ref{thm:qary-PACC-lower} and~\ref{thm:upper-PACC_q}, together with a simple repetition construction,	yield the following exact-rate regimes.	
\begin{corollary}\label{cor:short-length-repetition}
Let $n\ge2$ and $3\le k\le t$. Then the following exact rates hold.
	\begin{enumerate}\renewcommand{\labelenumi}{(\roman{enumi})}\setlength{\itemsep}{2pt}
	\item If $(k-1)\mid n$, then $R_{\mathrm{PACC}}(k,t,n)=\frac1{k-1}$.
	\item If $2\le n\le k-1$, then	$R_{\mathrm{PACC}}(k,t,n)=\frac1n$.
	\end{enumerate}
\end{corollary}
\begin{proof}
For~(i), Theorems~\ref{thm:qary-PACC-lower} and~\ref{thm:upper-PACC_q} give $R_{\mathrm{PACC}}(k,t,n)=\frac1{k-1}$ whenever $(k-1)\mid n$.
		
For~(ii), consider the repetition code $\mathcal C=\{(\alpha,\ldots,\alpha):\alpha\in Q\}$, which has $q$ codewords. For any nonempty coalition $\mathcal C_0\subseteq\mathcal C$, let $A\subseteq Q$ be the set of symbols corresponding to its codewords. Then $\operatorname{desc}(\mathcal C_0)=A^n$. Since each	$\alpha\in Q$ corresponds to the unique codeword $(\alpha,\ldots,\alpha)$, $\mathcal C_0$ is the unique parent set of $A^n$. Thus $\mathcal C$ is a $(k,t)$-PACC of rate $1/n$, giving $R_{\mathrm{PACC}}(k,t,n)\ge1/n$.		
Since $n\le k-1$, Theorem~\ref{thm:upper-PACC_q} yields $R_{\mathrm{PACC}}(k,t,n)\le \lceil n/(k-1)\rceil/n=1/n$.~
\end{proof}
	    
\begin{table*}[!ht] \small 
		\centering
		\caption{Bounds on $R_{\rm PACC}(k,t,n)$ for	$n,t\ge2$ as $q\to\infty$,  where $\delta(t,n)$ is defined in Theorem~\ref{eq:delta_tn}.}
		\label{tab:qary-PACC}
		\small
		\renewcommand{\arraystretch}{1.7}
		\setlength{\tabcolsep}{14pt}
		\begin{tabular}{@{}cccc@{}}
			\toprule
			Parameter range		& Lower bound		& Upper bound 	& Matching condition\\		\midrule
			$k=1$	& $\dfrac{t}{2t-1}$	& $\dfrac12+\delta(t,n)$ & --- \\ [9pt]
			
			$k=2$ & $\dfrac{t}{2t-1}$ & $\min\!\left\{	\dfrac12+\delta(t,n), \dfrac{\lceil2n/3\rceil}{n} \right\}$
			& $t=2$ and $3\mid n$\\ [9pt]
			
			$3\le k\le t,\, n\ge k$	& $\dfrac1{k-1}$ & $\dfrac{\lceil n/(k-1)\rceil}{n}$ & $(k-1)\mid n$\\[9pt]
			
			$3\le k\le t,\, 2\le n\le k-1$	& $\dfrac1{n}$ & $\dfrac1{n}$ &  Always	
              \\           \bottomrule
		\end{tabular}		
\end{table*}

In conclusion, Table~\ref{tab:qary-PACC} summarizes the above established upper and lower bounds on the asymptotic code rate of PACCs as $q\to\infty$ and indicates the parameter regimes in which these bounds coincide, thereby giving the optimal asymptotic code rate of $(k,t)$-PACCs in those regimes.

\section{Conclusion}
\label{Sec:conclusion}	
In this paper, we introduced $(k,t)$-anti-collusion codes with partial	traceability (PACCs) that bridge the gap between trace-one codes and trace-all fingerprinting codes.
A $(k,t)$-PACC guarantees the identification of at least $\min\{k,|\mathcal C_0|\}$ traitors from every coalition $\mathcal C_0$ of size at most $t$, where $1\le k\le t$.
We first developed a two-step tracing algorithm with $O(nM^t)$ time complexity.
Next, we established an equivalent characterization of $(k,t)$-PACCs in terms of forbidden $(k,t)$-configurations, which unifies the forbidden configurations for both $t$-MIPPCs when $k=1$ and $\bar t$-SCs when $k=t$. 

For binary PACCs, we derived lower bounds using constant-weight random coding with expurgation to eliminate all minimal forbidden configurations.
Moreover, we establish upper bounds for binary PACCs via entropy-based arguments.
The resulting numerical lower and upper bounds for binary PACCs not only provide rate bounds for all intermediate values $1\le k\le t$, but also improve the best-known bounds for binary $t$-MIPPCs (i.e., $k=1$) and $\bar t$-SCs (i.e., $k=t$). 
Finally, we derived lower bounds for $q$-ary PACCs of fixed length $n$ and sufficiently large $q$ via random coding. Together with known upper bounds for related codes, this yields the optimal asymptotic code rate of $q$-ary $(k,t)$-PACCs as $q\to\infty$ in certain parameter regimes, such as the cases when $3\le k\le t$ and $(k-1)\mid n$.

In future work, it would be of interest to narrow the	remaining gaps between the binary upper and lower bounds and to develop explicit constructions. Another direction is to design more efficient tracing	algorithms for PACCs.

\appendices	
\section{Proofs of Lemmas~\ref{lem:coverage-D} and~\ref{lem:pr-SJ-BJ-incidence} }
\label{app:probabi-lemma-lower}
\begin{IEEEproof}[\textnormal{\bfseries Proof of Lemma~\ref{lem:coverage-D}}]
If $d\leq1$, at least one $D\cap J_\ell$ is empty for $\ell\in[m]$, since each index in $D$ belongs to at most $m-2$ of $J_1,\ldots,J_m$. Thus $\mathcal B_{D}$ cannot occur and	$\Pr[\mathcal B_{D}]=0$. Assume henceforth that $d\geq2$, and relabel the elements of $D$ as $[d]$.

We first establish the first bound in \eqref{eq:Pi-cov}.	
For each $j\in D$, let $r_j=\big|\{\ell\in[m]:j\in J_\ell\}\big|$, then $1\leq r_j\leq m-2$ by the definition of $D$.
Counting incidences gives
$\sum_{\ell=1}^m |J_\ell|=ma+(m-1)b+\sum_{j\in D}r_j\leq mt$, and thus $\sum_{j\in D}r_j\leq m(t-a)-(m-1)b$.
Since $r_j\leq m-2$ and $d=|D|$, we also have $\sum_{j\in D}r_j\leq(m-2)d$. Therefore,
$\sum_{j\in D}r_j\leq \min\{m(t-a)-(m-1)b,(m-2)d\}=L.$
Since $\sum_{j\in D}r_j\leq L\leq(m-2)d$, we can choose integers $\rho_j$ satisfying $r_j\leq\rho_j\leq m-2$ and	$\sum_{j\in D}\rho_j=L$. 
We have $\boldsymbol\rho=(\rho_1,\ldots,\rho_d)\in\Phi$. 

For the fixed $i\in[n]$, let $D_0=\{j\in D:\Gamma_{i,j}=0\}$. 
By definition, $\mathcal B_{D}$ occurs if and only if $D_0\cap J_\ell\neq\emptyset$ for every $\ell\in[m]$.  
Since $r_j$  counts the number of sets $J_\ell$ containing $j$, whenever $\mathcal B_{D}$ occurs, $m\le\sum_{\ell=1}^m|D_0\cap J_\ell|=\sum_{j\in D_0}r_j\le\sum_{j\in D_0}\rho_j$.
Thus, if $\mathcal B_D$ occurs and $|D_0|=h$, then $D_0$ is among the $N_h(\boldsymbol\rho)$ subsets $S\subseteq [d]$ satisfying $|S|=h$ and $\sum_{j\in S}\rho_j\ge m$.
By independence, each such subset $S$ has probability  $\Pr[D_0=S]=(1-p_2)^h p_2^{d-h}$. Summing over $h$ yields
$$\Pr[\mathcal B_{D}]\leq\sum_{h=0}^d N_h(\boldsymbol\rho) (1-p_2)^h p_2^{d-h}.$$
Since $\boldsymbol\rho\in\Phi$, taking the maximum over $\boldsymbol\rho\in\Phi$ gives the first bound in \eqref{eq:Pi-cov}.
	
Next consider the second bound in \eqref{eq:Pi-cov}. For each $\ell\in [m]$, let $d_\ell=|D\cap J_\ell|$ and the event $\mathcal B_{D,\ell}=\{0\in \Gamma_{D\cap J_\ell}(i)\}$.
Then $\mathcal B_{D}=\bigcap_{\ell=1}^m \mathcal B_{D,\ell}$.
Since every $j\in D$ belongs to at most $m-2$ of the sets $J_\ell$, each independent entry $\Gamma_{i,j}$ with $j\in D$ appears in at most $m-2$ of the events $\mathcal B_{D,\ell}$. Applying Finner's inequality \cite{Finner1992} gives
	$$\Pr[\mathcal B_{D}]=\Pr\!\Big[\bigcap_{\ell=1}^m \mathcal B_{D,\ell}\Big] \leq \Big[\prod_{\ell=1}^m \Pr[\mathcal B_{D,\ell}] \Big]^{1/(m-2)}=\Big[	\prod_{\ell=1}^m(1-p_2^{d_\ell})
\Big]^{1/(m-2)}.$$
If $d_\ell=0$ for some $\ell\in[m]$, then $\Pr[\mathcal B_{D}]=0$, and the bound follows. Otherwise, all $d_\ell\geq1$  and $\sum_{\ell=1}^m d_\ell=\sum_{j\in D}r_j\le L$. Since $x\mapsto\ln(1-p_2^x)$ is increasing and concave for $x>0$, the product $\prod_{\ell=1}^m(1-p_2^{d_\ell})$ is maximized when $\sum_{\ell=1}^m d_\ell=L$ and the integers $d_\ell$ differ by at most one. 
Therefore,
$$\prod_{\ell=1}^m(1-p_2^{d_\ell})\leq\prod_{\ell=0}^{m-1}\left(1-p_2^{\lfloor(L+\ell)/m\rfloor}\right).$$
Combining the above inequalities gives the second bound in \eqref{eq:Pi-cov}. Taking the minimum of the two bounds completes the proof.
\end{IEEEproof}

\begin{IEEEproof}[\textnormal{\bfseries Proof of Lemma~\ref{lem:pr-SJ-BJ-incidence}}]
Let $b_\ell:=|B_\ell|$ and	$d_\ell:=|D\cap J_\ell|$. Since $J_\ell=I\cup\bigcup_{\ell'\ne \ell}B_{\ell'}\cup(D\cap J_\ell)$, the event $\mathcal S_{\mathcal J}$ can occur only if all entries indexed by $I$ are $1$, which occurs with probability $p_0^a$. 

Moreover, for $\mathcal S_{\mathcal J}$ to occur, at most one block $B_\ell$, $\ell\in[m]$, can satisfy $0\in \Gamma_{B_\ell}(i)$. Otherwise, suppose that $0\in \Gamma_{B_{\ell_1}}(i)$ and $0\in \Gamma_{B_{\ell_2}}(i)$ for distinct $\ell_1,\ell_2\in[m]$. Then every $\Gamma_{J_\ell}(i)$ contains $0$, since $J_{\ell_1}$ contains $B_{\ell_2}$, $J_{\ell_2}$ contains $B_{\ell_1}$, and every other $J_\ell$ contains both. Thus for any $\ell\in[m]$, $\Gamma_{J_\ell}(i)$ cannot equal $\{1\}$, implying $\mathcal S_{\mathcal J}$ cannot occur, a contradiction.	In the following, we consider two disjoint cases, conditioned on $\Gamma_I(i)=\{1\}$.

First, suppose $\Gamma_{\bigcup_\ell B_\ell}(i)=\{1\}$. Then $\mathcal S_{\mathcal J}$ occurs  if for some $\ell\in [m]$, $0\notin \Gamma_{D\cap J_\ell}(i)$, i.e., if the complement of $\mathcal B_{D}$ occurs, where $\mathcal B_{D}$ is defined in Lemma~\ref{lem:coverage-D}. The corresponding probability for $\mathcal S_{\mathcal J}$ occurring in this case is $p_1^b\big[1-\Pr[\mathcal B_{D}]\big]$.

Second, exactly one block, say $B_{\ell^*}$  with $\ell^*\in[m]$, satisfies  $0\in \Gamma_{B_{\ell^*} }(i)$.
Then every $\Gamma_{J_\ell}(i)$ with $\ell\ne \ell^*$ contains  $0$, while $\Gamma_{J_{\ell^*}}(i)=\{1\}$ if and only if $0\notin \Gamma_{D\cap J_{\ell^*}}(i)$. 
For this fixed ${\ell^*}$, the corresponding conditional  probability is $p_1^{b-b_{\ell^*}}(1-p_1^{b_{\ell^*}})p_2^{d_{\ell^*}}	=(p_1^{b-b_{\ell^*}}-p_1^b)p_2^{d_{\ell^*}}.$

Summing the second case over ${\ell^*}\in[m]$ and  multiplying by $p_0^a$, we obtain
\begin{equation*}\label{eq:absence-identity}
\Pr[\mathcal S_{\mathcal J}]=p_0^a\Big\{p_1^b\big[1-\Pr[\mathcal B_{D}]\big]
		+\sum_{\ell=1}^m(p_1^{b-b_\ell}-p_1^b)p_2^{d_\ell}	\Big\}.
\end{equation*}
The vector $(b_1,\ldots,b_m)$ is feasible in the minimization in~\eqref{eq:absence-bound}. Indeed, $b_\ell\geq k-a$ and $\sum_{\ell=1}^m b_\ell=b$, while $|J_\ell|=a+b-b_\ell+d_\ell\leq t$  implies $b_\ell\geq a+b-t$ for every $\ell\in[m]$. Moreover, $d_\ell\leq\min\{d,t-a-b+b_\ell\}$. 
Since $0<p_2<1$ and $p_1^{b-b_\ell}-p_1^b\geq0$, we have
$(p_1^{b-b_\ell}-p_1^b)p_2^{d_\ell}\ge (p_1^{b-b_\ell}-p_1^b) p_2^{\min\{d,t-a-b+b_\ell\}}$. 
Together with $\Pr[\mathcal B_D]\le F_D(m,a,b,d;p_2)$ from Lemma~\ref{lem:coverage-D}, this yields 
$\Pr[\mathcal S_{\mathcal J}]\ge\mu(\boldsymbol p)$.
By symmetry under interchanging $0$ and $1$, the same argument gives $\Pr\big[\Gamma_{J_\ell}(i)=\{0\}\text{ for some }\ell\in[m]\big]\geq\mu(\mathbf 1-\boldsymbol p).$

Now, we bound the probability that $\Gamma_{J_\ell}(i)=\{0,1\}$ for every $\ell\in[m]$.
First note that any two distinct sets $J_{\ell_1}$ and $J_{\ell_2}$ intersect. Indeed, since $m\geq3$, we can choose
$\ell\in[m]\setminus\{\ell_1,\ell_2\}$, so that $\emptyset\ne B_\ell\subseteq J_{\ell_1}\cap J_{\ell_2}$, where $|B_\ell|\geq k-a\geq1$.
Thus the event $\mathcal S_{\mathcal J}$, i.e., $\Gamma_{J_\ell}(i)=\{1\}$ for some $\ell\in[m]$, and the event $\Gamma_{J_\ell}(i)=\{0\}$ for some $\ell\in[m]$ are disjoint. Otherwise, for some $\ell_1,\ell_2\in[m]$, we would have $\Gamma_{J_{\ell_1}}(i)=\{1\}$ and $\Gamma_{J_{\ell_2}}(i)=\{0\}$, which is impossible since $J_{\ell_1}\cap J_{\ell_2}\ne\emptyset$.
Since these two events have probability at least $\mu(\boldsymbol p)$ and $\mu(\mathbf1-\boldsymbol p)$, respectively, the probability that $\Gamma_{J_\ell}(i)=\{0,1\}$ for every $\ell\in[m]$ is therefore at most $1-\mu(\boldsymbol p)-\mu(\mathbf1-\boldsymbol p)$.

Finally, the event $\Gamma_{J_1}(i)=\Gamma_{J_2}(i)=\cdots=\Gamma_{J_m}(i)$ is the disjoint union of the three cases in which the common symbol set is $\{0\}$, $\{1\}$, or $\{0,1\}$. Since $\bigcup_{\ell=1}^mJ_\ell=[s]$, the first two cases have  probabilities $(1-p_0)^a(1-p_1)^b(1-p_2)^d$ and $p_0^ap_1^bp_2^d$, respectively.
Combining these bounds with $\Pr[\Gamma_{J_1}(i)=\Gamma_{J_2}(i)=\cdots=\Gamma_{J_m}(i)]\leq1$,  gives  \eqref{eq:row-pr-Bj}. 
\end{IEEEproof}

\section{Proofs of Lemmas~\ref{lem:common-subcode-xor}, \ref{lem:ub-entropy} and~\ref{lem:up-fpc-disjunct} } 
\label{app:pacc-binary-entropy}
\begin{IEEEproof}[\textnormal{\bfseries Proof of Lemma~\ref{lem:common-subcode-xor}}]
For (i), let $\mathcal S=\operatorname{desc}(\mathcal C_0\cup\mathcal C_1)$. Since $|\mathcal C_0\cup\mathcal C_\ell|=a+ r\le t$ for every $\ell\in[m]$, each $\mathcal C_0\cup\mathcal C_\ell$ belongs to	$\mathcal P_t(\mathcal S)$. By the $(k,t)$-PACC property, $|\bigcap_{\mathcal C'\in\mathcal P_t(\mathcal S)}\mathcal C'|	\ge\min\{k,a+ r\}$.
Moreover, $\bigcap_{\mathcal C'\in\mathcal P_t(\mathcal S)}\mathcal C'	\subseteq\bigcap_{\ell=1}^{m}(\mathcal C_0\cup\mathcal C_\ell)$. Since $\mathcal C_\ell\cap\mathcal C_0=\emptyset$ for every $\ell$,	the latter intersection is	$\mathcal C_0\cup(\bigcap_{\ell=1}^{m}\mathcal C_\ell)$.	Thus $a+|\bigcap_{\ell=1}^{m}\mathcal C_\ell|\ge\min\{k,a+ r\}$, which gives (i).
		
For (ii),  
let $1\le r\le \lceil (t-a)/2\rceil$ and suppose, to the contrary, that two distinct $r$-subcodes
$\mathcal C_{1},\mathcal C_{2}\subseteq\mathcal C\setminus\mathcal C_0$ satisfy $ \bigoplus_{I_*}(\mathcal C_{1})=\bigoplus_{I_*}(\mathcal C_{2})$. Let $\mathcal C_{1}\triangle\mathcal C_{2}=(\mathcal C_{1}\setminus\mathcal C_{2})\cup (\mathcal C_{2}\setminus\mathcal C_{1})$ be their symmetric difference.
Since $|\mathcal C_{1}|=|\mathcal C_{2}|=r$, we have $|\mathcal C_{1}\triangle\mathcal C_{2}|=2h$, where $1\le h\le r$.
For each $\mathbf c\in\mathcal C_{1}\triangle\mathcal C_{2}$, let $\mathcal E_{\mathbf c}
=\mathcal C_0\cup ((\mathcal C_{1}\triangle\mathcal C_{2})\setminus\{\mathbf c\})$.
Since $h\le\lceil (t-a)/2\rceil$, $|\mathcal E_{\mathbf c}|=a+2h-1 \le a+2\lceil (t-a)/2\rceil-1\le t$.

We show that all $\mathcal E_{\mathbf c}$ have the same descendant.
If $i\notin I_{*}$, then $\mathcal C_0(i)=\{0,1\}$, and hence $\mathcal E_{\mathbf c}(i)=\{0,1\}$ for every $\mathbf c\in\mathcal C_{1}\triangle\mathcal C_{2}$.
If $i\in I_{*}$, then $ \bigoplus_{I_*}(\mathcal C_{1})=\bigoplus_{I_*}(\mathcal C_{2})$ gives
$\sum_{\mathbf c\in\mathcal C_{1}\triangle\mathcal C_{2}}\mathbf c(i) \equiv0\pmod 2$.
Thus the number of ones in the $i$th coordinate among the codewords of $\mathcal C_{1}\triangle\mathcal C_{2}$ is even. Since $|\mathcal C_{1}\triangle\mathcal C_{2}|$ is even, the number of zeros is also even. Thus every symbol occurring at  coordinate $i$ among the codewords of $\mathcal C_1\triangle\mathcal C_2$ occurs at least twice, so deleting any one codeword from $\mathcal C_1\triangle\mathcal C_2$ does not change the set of symbols occurring at coordinate $i$, i.e., $\mathcal C_{1}\triangle\mathcal C_{2}(i)=((\mathcal C_{1}\triangle\mathcal C_{2})\setminus\{\mathbf c\})(i)$ for $i\in I_{*}$ and $\mathbf c\in\mathcal C_{1}\triangle\mathcal C_{2}$. Therefore, $\operatorname{desc}(\mathcal E_{\mathbf c}) =\operatorname{desc}(\mathcal E_{\mathbf c'})$ for any $\mathbf c,\mathbf c'\in\mathcal C_{1}\triangle\mathcal C_{2}$.
Denote this common descendant by $\mathcal S'$.

By definition, $\mathcal C_0\subseteq\mathcal E_{\mathbf c}$ for every $\mathbf c\in\mathcal C_{1}\triangle\mathcal C_{2}$, whereas $\mathbf c\notin\mathcal E_{\mathbf c}$.
Thus $\bigcap_{\mathbf c\in\mathcal C_{1}\triangle\mathcal C_{2}} \mathcal E_{\mathbf c}=\mathcal C_0$.
Since every $\mathcal E_{\mathbf c}$ belongs to $\mathcal P_t(\mathcal S')$,
$\bigcap_{\mathcal C'\in\mathcal P_t(\mathcal S')}\mathcal C' \subseteq\mathcal C_0$, and therefore
$|\bigcap_{\mathcal C'\in\mathcal P_t(\mathcal S')}\mathcal C'| \le a$.
On the other hand, the $(k,t)$-PACC property gives $|\bigcap_{\mathcal C'\in\mathcal P_t(\mathcal S')}\mathcal C'| \ge\min\{k,a+2h-1\}>a$, since $a<k$ and $h\ge1$. This contradiction proves (ii).	

It remains to prove (iii).
Part (ii), applied with $r=1$, implies that the projection onto $I_*$ is injective, since the modulo-two sum of a $1$-subcode is simply its unique codeword. 
As coordinate complementation preserves injectivity, we have $|\mathcal D_{\mathcal C_0}|=M-a$.
 
Suppose, to the contrary, that $\mathcal D_{\mathcal C_0}$ is not $(k-a-1)$-cover-free. Then there exist $\mathcal D'\subseteq\mathcal D_{\mathcal C_0}$
with $|\mathcal D'|\le k-a-1$ and $\mathbf d\in\mathcal D_{\mathcal C_0}
\setminus\mathcal D'$ such that, whenever $\mathbf d(i)=1$, some $\mathbf d'\in\mathcal D'$ satisfies $\mathbf d'(i)=1$.
Let $\mathcal C'$ and $\mathbf c$ be the corresponding original subcode and codeword in $\mathcal C$.

We show that adding $\mathbf c$ to $\mathcal C_0\cup\mathcal C'$ does not change its descendant. For $i\notin I_*$, we have $\mathcal C_0(i)=\{0,1\}$, so adding $\mathbf c$ does not change the descendant at coordinate $i$. 
For $i\in I_*$, if $\mathbf d(i)=0$, then $\mathbf c(i)$ equals the unique symbol in $\mathcal C_0(i)$. If $\mathbf d(i)=1$, then there exists $\mathbf d'\in\mathcal D'$ with $\mathbf d'(i)=1$, implying that $\mathbf c(i)\in\mathcal C'(i)$.
Consequently, $\operatorname{desc}(\mathcal C_0\cup\mathcal C')=\operatorname{desc}(\mathcal C_0\cup\mathcal C'\cup\{\mathbf c\})$.
Since the two subcodes are distinct and have sizes at most $k$, this contradicts the $\bar k$-separability of $\mathcal C$ established in Proposition~\ref{propo-PACC-relation}(ii), which proves (iii).	
\end{IEEEproof}

\begin{IEEEproof}[\textnormal{\bfseries Proof of Lemma~\ref{lem:ub-entropy}}]
Let $x=\min\{k-a,r\}$. For each possible descendant $\mathcal S$, Lemma~\ref{lem:common-subcode-xor}(i) guarantees that all $r$-subcodes of
$\mathcal C\setminus\mathcal C_0$ producing $\mathcal S$ share at least $x$ codewords.
Fix $x$ such common codewords $\mathbf c_1,\ldots,\mathbf c_x$, so that they are determined by $\mathcal S$. Since $\mathcal C'$ is chosen uniformly, we have
$H(\mathcal C')=\log_2\binom{M-a}{r}$.

To prove (i), note that every $\mathcal C'$ producing $\mathcal S$ contains
$\mathbf c_1,\ldots,\mathbf c_x$. Thus, $H(\mathcal C'\mid\mathcal S) \le\log_2\binom{M-a-x}{r-x}$. Since $\mathcal S$ is determined by $\mathcal C'$,
the chain rule gives $$H(\mathcal S)\ge \log_2\binom{M-a}{r}-\log_2\binom{M-a-x}{r-x}
=x\log_2 M-O_{k,t}(1),$$ which proves (i).

For (ii), Lemma~\ref{lem:common-subcode-xor}(ii) shows that the modulo-two-sum map is injective for $r\le\lceil(t-a)/2\rceil$. Thus
$H\bigl(\bigoplus_{I_*}(\mathcal C')\bigr)=\log_2\binom{M-a}{r}=r\log_2 M-O_{k,t}(1),$ which proves (ii).

We next prove (iii). Let $b=\max\{r-x-\lceil(t-a)/2\rceil,0\}$.
For each $\mathcal C'$, choose $b$ additional codewords from $\mathcal C'\setminus\{\mathbf c_1,\ldots, \mathbf c_x\}$. 
Given $\mathcal S$, $\bigoplus_{I_*}(\mathcal C')$, and these additional codewords, the modulo-two sum of the remaining $r-x-b$ codewords is determined. 
Since $0\le r-x-b\le\lceil(t-a)/2\rceil$, Lemma~\ref{lem:common-subcode-xor}(ii) implies that these remaining codewords are uniquely determined.
Thus, for each fixed pair $(\mathcal S,\bigoplus_{I_*}(\mathcal C'))$, each choice of  the $b$ additional codewords determines at most one $\mathcal C'$. Consequently, there are at most
$\binom{M-a}{b}$ possible choices of $\mathcal C'$. Thus,
$$ H\bigl(\mathcal S,\bigoplus_{I_*}(\mathcal C')\bigr) \ge \log_2\binom{M-a}{r}
-\log_2\binom{M-a}{b} =(r-b)\log_2 M-O_{k,t}(1).$$
Since $r-b=\min\{r,k-a+\lceil(t-a)/2\rceil\}$, this proves (iii).

We now consider (iv) and (v), where $a=0$ and $r>k$, so $x=k$. 
Observe that $\mathbf Y$, together with any nonempty subset $\mathcal A$ of
$\mathcal C'\setminus \{\mathbf c_1,\ldots,\mathbf c_k\}$, determines $\mathcal S$. Indeed, choosing any $\mathbf c\in\mathcal A$, we have $\mathcal S(i)=\{\mathbf c(i)\}$ if $Y_i=0$ and $\mathcal S(i)=\{0,1\}$ if $Y_i=1$.
Consequently, the common codewords $\mathbf c_1,\ldots,\mathbf c_k$ are determined by $(\mathbf Y,\mathcal A)$.

For (iv), let $\mathcal A=\mathcal C'\setminus \{\mathbf c_1,\ldots,\mathbf c_k\}$,
which contains $r-k\ge1$ codewords. 
Since $\mathcal C'=\mathcal A\cup\{\mathbf c_1,\ldots,\mathbf c_k\}$, the pair $(\mathbf Y,\mathcal A)$ uniquely determines $\mathcal C'$.
Thus, for each fixed $\mathbf Y$, there are at most $\binom{M}{r-k}$ possible choices of $\mathcal C'$, giving 
$$H(\mathbf Y) \ge\log_2\binom Mr-\log_2\binom M{r-k} =k\log_2 M-O_{k,t}(1),$$
which proves (iv).

Finally, consider (v), where $r>k+\lceil t/2\rceil$. For each $\mathcal C'$, choose
$r-k-\lceil t/2\rceil$ codewords from $\mathcal C'\setminus \{\mathbf c_1,\ldots,\mathbf c_k\}$, and denote their set by $\mathcal A$.
Since $\mathcal A$ is nonempty and $\mathbf Z$ determines $\mathbf Y$,
the pair $(\mathbf Z,\mathcal A)$ determines $\mathcal S$ and hence $\mathbf c_1,\ldots,\mathbf c_k$.

Moreover, $(\mathbf Z,\mathcal A)$ determines the modulo-two sum of all codewords in
$\mathcal C'$. Indeed, if $Z_i\in\{0,1\}$, this sum equals $Z_i$. If $Z_i=\star$,
all codewords in $\mathcal C'$ have the same symbol at coordinate $i$, so the
sum equals $(r\bmod 2)\cdot\mathbf c(i)$ for any $\mathbf c\in\mathcal A$.

After removing $\mathbf c_1,\ldots, \mathbf c_k$ and the codewords in
$\mathcal A$, exactly $\lceil t/2\rceil$ codewords remain. Their modulo-two sum
is determined by $(\mathbf Z,\mathcal A)$. By Lemma~\ref{lem:common-subcode-xor}(ii),
applied with $\mathcal C_0=\emptyset$, these remaining codewords are uniquely
determined. Thus, each choice of $\mathcal A$ determines at most one $\mathcal C'$, so for each fixed $\mathbf Z$, there are at most $\binom{M}{r-k-\lceil t/2\rceil}$ possible choices of $\mathcal C'$, giving
$$ H(\mathbf Z) \ge\log_2\binom Mr -\log_2\binom M{r-k-\lceil t/2\rceil} =\bigl(k+\lceil t/2\rceil\bigr) \log_2 M-O_{k,t}(1).$$
This proves (v) and completes the proof.
\end{IEEEproof}

\begin{IEEEproof}[\textnormal{\bfseries Proof of Lemma~\ref{lem:up-fpc-disjunct}}]
First suppose that $\mathcal C$ is $t$-frameproof. Assign each of the $n$ coordinates independently and uniformly to one of $t$ labeled classes $L_1,\ldots,L_t$. 
For each $\mathbf c\in\mathcal C$, call $L_\ell$ a \emph{distinguishing class} for $\mathbf c$ if, for every $\mathbf c'\in\mathcal C\setminus\{\mathbf c\}$, there exists $i\in L_\ell$ such that  $\mathbf c(i)\neq \mathbf c'(i)$.
We claim that  every assignment has at least one distinguishing class for each $\mathbf c\in\mathcal C$. 
Otherwise, for each $\ell\in[t]$, there exists $\mathbf c_\ell \in\mathcal C\setminus\{\mathbf c\}$ such that $\mathbf c(i)= \mathbf c_\ell(i)$ for all $i\in L_\ell$. Since $L_1,\ldots,L_t$ cover $[n]$, the set $\mathcal C'= \{\mathbf c_1,\ldots,\mathbf c_t\}$ satisfies $\mathbf c(i)\in \mathcal C'(i)$ for each $i\in[n]$. As $|\mathcal C'|\le t$ and $\mathbf c\notin\mathcal C'$, this contradicts the $t$-frameproof property. 
Since the $t$ classes are symmetric under the random assignment, each fixed  $L_\ell$ is a  distinguishing class for $\mathbf c$ with probability  at least $1/t$.

Let $\mathbf X=(X_1,\ldots,X_n)$ be uniformly distributed over $\mathcal C$.
Thus, $\Pr(X_i=1)=\omega_i$ and $H(X_i)=h_2(\omega_i)$.
For a fixed class label $\ell\in[t]$, let $V_i=X_i$ if $i\in L_\ell$ and $V_i=\star$ otherwise, where $\star\notin\{0,1\}$.
Since the erasure event $V_i=\star$ is independent of $X_i$, and $X_i$ is completely determined whenever $V_i\ne\star$, we have
$H(X_i\mid V_i)=(1-1/t)H(X_i)=(1-1/t)h_2(\omega_i).$
Consequently, $I(X_i;V_i)=H(X_i)-H(X_i\mid V_i)= h_2(\omega_i)/t$.

Next suppose that $\mathcal C$ is $t$-cover-free. 
Consider the same random partition $L_1,\ldots,L_t$ of $[n]$.
For each $\mathbf c\in\mathcal C$, 
call $L_\ell$ a \emph{distinguishing class} for $\mathbf c$ if, for every $\mathbf c'\in\mathcal C\setminus\{\mathbf c\}$, there exists $i\in L_\ell$ such that  $\mathbf c(i)=1$ and $\mathbf c'(i)=0$. Again, every assignment has at least one distinguishing class.
Otherwise, for each $\ell\in[t]$, there exists $\mathbf c_\ell \in\mathcal C\setminus\{\mathbf c\}$ such that $\mathbf c_\ell(i)=1$ whenever $i\in L_\ell$ and $\mathbf c(i)=1$. 
Since $L_1,\ldots,L_t$ cover $[n]$, the set $\mathcal C'= \{\mathbf c_1,\ldots,\mathbf c_t\}$ satisfies $1\in \mathcal C'(i)$  whenever $\mathbf c(i)=1$, contradicting the $t$-cover-free property. By symmetry among the $t$ classes, each fixed $L_\ell$ is distinguishing for $\mathbf c$ with probability at least $1/t$.

For the cover-free case, use the same uniformly distributed input $\mathbf X$.
For a fixed class label $\ell$, let $V_i=1$ if $X_i=1$ and $i\in L_\ell$, and $V_i=0$
otherwise. Then $\Pr(V_i=1\mid X_i=1)=1/t$ and $\Pr(V_i=1\mid X_i=0)=0$.
By the law of total probability, $\Pr[V_i=1]= \omega_i/t$, and thus $H(V_i)=h_2(\omega_i/t)$.
Moreover, when $X_i=0$, $V_i$ is always zero, so $H(V_i\mid X_i=0)=0$, and
when $X_i=1$, $V_i$ equals one with probability $1/t$. 
Therefore, $H(V_i\mid X_i)=\omega_i h_2(1/t)$. 
Consequently, $I(X_i;V_i)=H(V_i)-H(V_i\mid X_i) =h_2(\omega_i/t)-\omega_i h_2(1/t)$.

We now establish a common information bound for both cases. Let  $W(v_i\mid \mathbf c(i))= \Pr[V_i=v_i\mid X_i=\mathbf c(i)]$ denote the corresponding single-coordinate transition probability for every $\mathbf c\in\mathcal C$, where $v_i\in\{0,1,\star\}$ in the  $t$-frameproof case  and $v_i\in\{0,1\}$ in the $t$-cover-free case. Let $\mathbf V=(V_1,\ldots,V_n)$ denote the channel output vector.
Since the channel is used independently across the $n$ coordinates, its transition probability satisfies $W^{\otimes n}(\mathbf v\mid\mathbf c)=\prod_{i=1}^n W(v_i\mid \mathbf c(i))$, where $\mathbf v=(v_1,\ldots,v_n)$.  
For each $\mathbf c\in\mathcal C$, let $G_{\mathbf c}$ denote the set of output vectors  that can be produced by $\mathbf c$ but not by any other codeword. 
By the preceding arguments, whenever the retained class $L_\ell$ is distinguishing for $\mathbf c$, the resulting output belongs to $G_{\mathbf c}$. 
Thus, $W^{\otimes n}(G_{\mathbf c}\mid\mathbf c)\ge 1/t$. Moreover, the sets $G_{\mathbf c}$ are pairwise disjoint.

Let $\widetilde P(\mathbf v)=\prod_{i=1}^n\Pr[V_i=v_i]$.
For each $\mathbf c\in\mathcal C$, let $\mu_{\mathbf c}$ and $\sigma_{\mathbf c}^2$ denote the mean and variance of $\log_2 \frac{W^{\otimes n}(\mathbf V\mid\mathbf c)}{\widetilde P(\mathbf V)}$ under $W^{\otimes n}(\cdot\mid\mathbf c)$.
Since $\mathbf X$ is uniformly distributed over $\mathcal C$, we have
\begin{align*}
\frac{1}{M}\sum_{\mathbf c\in\mathcal C}\mu_{\mathbf c} &=\frac{1}{M}\sum_{\mathbf c\in\mathcal C}\sum_{\mathbf v}W^{\otimes n}(\mathbf v\mid\mathbf c)\log_2\frac{W^{\otimes n}(\mathbf v\mid\mathbf c)}{\widetilde P(\mathbf v)}
=\frac{1}{M}\sum_{\mathbf c\in\mathcal C}\sum_{\mathbf v}W^{\otimes n}(\mathbf v\mid\mathbf c) \sum_{i=1}^n \log_2\frac{W(v_i\mid \mathbf c(i))} {\Pr[V_i=v_i]} \\
&=\sum_{i=1}^n \frac{1}{M} \sum_{\mathbf c\in\mathcal C}\sum_{\mathbf v} W^{\otimes n}(\mathbf v\mid\mathbf c)  \log_2\frac{W(v_i\mid \mathbf c(i))} {\Pr[V_i=v_i]}
=\sum_{i=1}^n I(X_i;V_i).
\end{align*}
where the last equality follows from the definition of mutual information.
For the variance bound, since the channel outputs $V_1,\ldots,V_n$ are independent given the input codeword $\mathbf c$, using $\operatorname{Var}(Z)\le\mathbb E[Z^2]$ gives
\begin{align*}
\frac1M\sum_{\mathbf c\in\mathcal C}\sigma_{\mathbf c}^2
&\le\frac1M\sum_{\mathbf c\in\mathcal C}\sum_{i=1}^n\sum_{v_i}W(v_i\mid \mathbf c(i))
\left(\log_2\frac{W(v_i\mid \mathbf c(i))}{\Pr[V_i=v_i]}\right)^2\\
&\le 2n(\log_2t)^2 +2\sum_{i=1}^n\sum_{v_i} \Pr[V_i=v_i] \left(\log_2\Pr[V_i=v_i]\right)^2=O_t(n).
\end{align*}
The second follows from $(a-b)^2\le2a^2+2b^2$, the fact that every positive transition probability of $W$ is at least $1/t$, and $\frac1M\sum_{\mathbf c\in\mathcal C} W(v_i\mid c(i))=\Pr[V_i=v_i]$. The final bound holds since the output alphabet has size at most three and $x(\log_2x)^2$ is bounded on $[0,1]$.

For each $\mathbf c\in \mathcal C$, Chebyshev's inequality gives $\Pr\left[\log_2\frac{W^{\otimes n}(\mathbf V\mid\mathbf c)}{\widetilde P(\mathbf V)}> \mu_{\mathbf c}+\sqrt{2t}\,\sigma_{\mathbf c} \mid \mathbf X=\mathbf c\right]\le \frac{1}{2t}$.
Since $W^{\otimes n}(G_{\mathbf c}\mid\mathbf c)\ge 1/t$, the outputs $\mathbf v\in G_{\mathbf c}$ satisfying $\log_2\frac{W^{\otimes n}(\mathbf v\mid\mathbf c)}{\widetilde P(\mathbf v)}\le \mu_{\mathbf c}+\sqrt{2t}\,\sigma_{\mathbf c}$ have total probability at least $1/(2t)$ under $W^{\otimes n}(\cdot\mid\mathbf c)$.
For each such output $\mathbf v$, we have $\widetilde P(\mathbf v)\ge 2^{-\mu_{\mathbf c}-\sqrt{2t}\,\sigma_{\mathbf c}}W^{\otimes n}(\mathbf v\mid\mathbf c).$
Summing over these outputs and noting that $\widetilde P(G_{\mathbf c})=\sum_{\mathbf v\in G_{\mathbf c}}\widetilde P(\mathbf v)$, we obtain $\widetilde P(G_{\mathbf c})\ge \frac1{2t}2^{-\mu_{\mathbf c}-\sqrt{2t}\,\sigma_{\mathbf c}}.$
Since the sets $G_{\mathbf c}$ are disjoint, we have
\begin{align*}
1\ge\sum_{\mathbf c\in\mathcal C}\widetilde P(G_{\mathbf c})\ge\frac1{2t}\sum_{\mathbf c\in\mathcal C}2^{-\mu_{\mathbf c}-\sqrt{2t}\sigma_{\mathbf c}} \ge \frac{M}{2t}2^{-\frac1M\sum_{\mathbf c\in\mathcal C}(\mu_{\mathbf c}+\sqrt{2t}\sigma_{\mathbf c})},
\end{align*}
where the last inequality follows from Jensen's inequality.
Taking logarithms and applying Cauchy--Schwarz, together with the variance bound, we obtain
$\log_2M\le\frac1M\sum_{\mathbf c\in\mathcal C}\mu_{\mathbf c}+\sqrt{\frac{2t}{M}
\sum_{\mathbf c\in\mathcal C}\sigma_{\mathbf c}^2}+\log_2(2t)  \le \sum_{i=1}^n I(X_i;V_i)+O_t(\sqrt n+1).$
Substituting the single-coordinate mutual information expressions for the two cases completes the proof.
\end{IEEEproof}


\begin{thebibliography}{99}
\bibliographystyle{plain}
	
\bibitem{Alon-Asodi-Trace_many-07}
N. Alon and V. Asodi, ``Tracing many users with almost no rate penalty,'' {\it IEEE Trans. Inf. Theory}, vol. 53, no. 1, pp. 437--439, Jan. 2007.

\bibitem{Barg-Blakley-Kabatiansky-03IT}
A. Barg, G. R. Blakley, and G. A. Kabatiansky,  ``Digital fingerprinting codes: Problem statements, constructions, identification of traitors,'' {\it IEEE Trans. Inf. Theory}, vol. 49, no. 4, pp. 852--865, Apr. 2003.
		
\bibitem{Barg-Cohen-E-K-Zemor}
A. Barg, G. Cohen, S. Encheva, G. Kabatiansky, and G. Z\'{e}mor, ``A hypergraph approach to the identifying parent property: The case	of multiple parents,'' {\it SIAM J. Discrete Math.}, vol. 14, no. 3, pp. 423--431, 2001.

\bibitem{Blackburn-IPP-03JCTA}
S. R. Blackburn, ``An upper bound on the size of a code with the $k$-identifiable parent property,'' {\it  J. Combin. Theory, Ser. A}, vol. 102, no. 1,	pp. 179--185, 2003.

\bibitem{Blackburn-03SIAM-DM}
S. R. Blackburn, ``Frameproof codes,'' {\it SIAM J. Discrete Math.}, vol. 16, no. 3, pp. 499--510, 2003.

\bibitem{Blackburn-15}
S. R. Blackburn, ``Probabilistic existence results for separable codes,'' {\it IEEE Trans. Inf. Theory}, vol. 61, no. 11, pp. 5822--5827, Nov. 2015. 
				
\bibitem{Boneh-Shaw}
D. Boneh and J. Shaw, ``Collusion-secure fingerprinting for digital data,'' {\it IEEE Trans. Inf. Theory}, vol. 44, no. 5,  pp. 1897--1905, Sep. 1998.

\bibitem{Chang-Wolf}
S.-C. Chang and J. K. Wolf,  ``On the $T$-user $M$-frequency noiseless multiple-access channel with and without intensity information,'' {\it IEEE Trans. Inf. Theory}, vol. 27, no. 1, pp. 41--48, Jan. 1981. 
		
\bibitem{Cheng-F-J-L-Miao}
M. Cheng, H.-L. Fu, J. Jiang, Y.-H. Lo, and Y. Miao, ``Codes with the identifiable parent property for multimedia fingerprinting,'' {\it Designs, Codes Cryptogr.}, vol. 83, no. 1, pp. 71--82, 2017.
		
\bibitem{Cheng-Ji-Miao12}
M. Cheng, L. Ji, and Y. Miao, ``Separable codes,''	{\it IEEE Trans. Inf. Theory}, vol. 58, no. 3, pp. 1791--1803, Mar. 2012.
		
		
\bibitem{Cheng-Miao}
M. Cheng and Y. Miao, ``On anti-collusion codes and detection algorithms for multimedia fingerprinting,'' {\it  IEEE Trans. Inf. Theory}, vol. 57, no. 7, pp. 4843--4851, Jul. 2011.
		
\bibitem{Chor-F-N-Pinkas}
B. Chor, A. Fiat, M. Naor, and B. Pinkas, ``Tracing traitors,'' {\it  IEEE Trans. Inf. Theory}, vol. 46, no. 3, pp. 893--910, May 2000.

\bibitem{Csuros-Ruszinko}
M. Cs{\H u}r{\" o}s and M. Ruszink\'{o}, ``Single-user tracing and disjointly superimposed codes,'' {\it  IEEE Trans. Inf. Theory}, vol. 51, no. 4, pp. 1606--1611, Apr. 2005.

\bibitem{Dyachkov2019Separable}
A. G. D'yachkov, N. A. Polyanskii, V. Y. Shchukin, and I. V. Vorobyev, ``Separable codes for the symmetric multiple-access channel,'' {\it IEEE Trans. Inf. Theory}, vol.~65, no.~6, pp.~3738--3750, Jun. 2019.

\bibitem{Egorova-16ISIT}
E. Egorova, M. Fernandez, G. Kabatiansky, and M. H. Lee, ``Signature codes for the A-channel and collusion-secure multimedia fingerprinting codes,''  in {\it Proc. IEEE Int. Symp. Inf. Theory (ISIT)}, Jul. 2016, pp. 3043--3047.    

\bibitem{Erdos-85IJM}
P. Erd\H{o}s, P. Frankl, and Z. F\"uredi,
``Families of finite sets in which no set is covered by the union of $r$ others,'' {\it  Israel J. Math.}, vol. 51, nos. 1--2, pp. 79--89, 1985.  
		
\bibitem{FGHM}
J. Fan, Y. Gu, M. Hachimori, and Y. Miao, ``Signature codes for weighted binary adder channel and multimedia fingerprinting,'' {\it IEEE Trans. Inf. Theory}, vol. 67, no. 1, pp. 200--216, Jan. 2021.

\bibitem{Fernandez-23TIT}
M. Fern\'{a}ndez, J. Livieratos, and S. Mart\'{i}n, ``Bounds and constructions of parent identifying schemes via the algorithmic version of the Lov\'{a}sz local lemma,'' {\it  IEEE Trans. Inf. Theory}, vol. 69, no. 11, pp. 7049--7069, Nov. 2023.    
		
\bibitem{Finner1992}
H. Finner, ``A generalization of H\"older's inequality and some probability inequalities,'' {\it Annals of Probability}, vol. 20, no. 4, pp. 1893--1901, 1992.		
		
\bibitem{Gao-Ge-14}
F. Gao and G. Ge, ``New bounds on separable codes for multimedia fingerprinting,'' {\it IEEE Trans. Inf. Theory}, vol. 60, no. 9, pp. 5257--5262, Sep. 2014.
		
\bibitem{Gu-C-K-Miao}
Y. Gu, M. Cheng, G. Kabatiansky, and Y. Miao, ``Probabilistic existence results for parent-identifying schemes,'' {\it IEEE Trans. Inf. Theory}, vol. 65, no. 10, pp. 6160--6170, Oct. 2019.
		
\bibitem{Gu-V-Miao}
Y. Gu, I. Vorobyev, and Y. Miao, ``Secure codes with list decoding,'' {\it IEEE Trans. Inf. Theory}, vol. 70, no. 4, pp. 2430--2442, Apr. 2024.
		
\bibitem{Hollmann-L-L-T}
H. D. L. Hollmann, J. H. van Lint, J.-P. Linnartz, and L. M. G. M. Tolhuizen, ``On codes with the identifiable parent property,'' {\it  J. Combin. Theory, Ser. A}, vol. 82, no. 2, pp. 121--133, 1998.
		
\bibitem{Jiang-Gu-Cheng2020}
J. Jiang, Y. Gu, and M. Cheng, ``Multimedia IPP codes with efficient tracing,'' {\it  Designs, Codes Cryptogr.}, vol.  88, no. 5, pp. 851--866, 2020.
		
\bibitem{Jiang-Wen-Cheng2026}
J. Jiang,  C. Wen, and M. Cheng, ``On anti-collusion codes for averaging attack in multimedia fingerprinting,'' {\it  Designs, Codes Cryptogr.}, vol. 94, no. 5,  2026.
		
\bibitem{Laczay-Ruszinko}
B. Laczay and M. Ruszink\'{o}, ``Multiple user tracing codes,'' in {\it Proc. IEEE Int. Symp. Inf. Theory (ISIT)}, Jul.  2006, pp. 1900--1904.

\bibitem{Liu-Ma-Shangguan-25IT} 
M. Liu, Z. Ma, and C. Shangguan, ``Near optimal probabilistic constructions of frameproof codes,'' {\it IEEE Trans. Inf. Theory}, vol. 71, no. 6, pp. 4137--4144, Jun. 2025.

\bibitem{Kautz-Singleton-64TIT}
W. H. Kautz and R. C. Singleton, ``Nonrandom binary superimposed codes,'' {\it  IEEE Trans. Inf. Theory}, vol. 10, no. 4, pp. 363--377, Oct. 1964. 

\bibitem{Schwartz-04}
M. Schwartz, Mobile wireless communications, Cambridge, U.K.: Cambridge Univ. Press, 2004.
				
\bibitem{Shangguan-17}
C. Shangguan, X. Wang, G. Ge, and Y. Miao, ``New bounds for frameproof codes,'' {\it  IEEE Trans. Inf. Theory}, vol. 63, no. 11, pp. 7247--7252, Nov. 2017.
				       
\bibitem{Staddon-Stinson-Wei01}
J. N. Staddon, D. R. Stinson, and R. Wei, ``Combinatorial properties of frameproof and traceability codes,'' {\it IEEE Trans. Inf. Theory}, 	vol. 47, no. 3, pp. 1042--1049, Mar. 2001.

\bibitem{Stinson2000CoverFree}
D. R. Stinson, R. Wei, and L. Zhu, ``Some new bounds for cover-free families,'' {\it  J. Combin. Theory, Ser. A}, vol. 90, no. 1, pp. 224--234, 2000.

\bibitem{Trappe-WuETAL2003}
W. Trappe, M. Wu, Z. J. Wang, and K. J. R. Liu, ``Anti-collusion fingerprinting for multimedia,'' {\it IEEE Trans. Signal Process.}, vol. 51, no. 4, pp. 1069--1087, Apr. 2003.		

\bibitem{Vorobev2022Separating}
I. V. Vorob'ev and V. S. Lebedev, ``Improved upper bounds for the rate of separating and completely separating codes,'' {\it Problems Inf. Transm.}, vol.~58, no.~3, pp.~242--253, 2022.

        
\bibitem{Wu-T-W-Liu}
M. Wu, W. Trappe, Z. J. Wang, and K. J. R. Liu, ``Collusion-resistant fingerprinting for multimedia,'' {\it IEEE Signal Process. Mag.}, vol. 21, no. 2, pp. 15--27, Mar. 2004.
		
\bibitem{Yang-Gu-Zhang-23ISIT}
H. Yang, Y. Gu, and Y. Zhang, ``Bounds for binary multimedia codes with the identifiable parent property,'' in {\it Proc. IEEE Int. Symp. Inf. Theory (ISIT)}, Jun. 2023, pp. 2434--2439.
		
\bibitem{Zhao-Zhang24}
Y. Zhao and X. Zhang,	``Improved upper bounds for wide-sense frameproof codes,''	{\it IEEE Trans. Inf. Theory}, vol. 70, no. 12, pp. 8636--8646, Dec. 2024.
				
\end{thebibliography}
\end{document}